\documentclass[gmd, manuscript, english]{copernicus}
\nolinenumbers
\usepackage{tabularx}
\usepackage{cancel}
\usepackage{multirow}
\usepackage{supertabular}
\usepackage{algorithmic}
\usepackage{algorithm}
\usepackage{amsthm}
\usepackage{float}
\usepackage{subfig}
\usepackage{rotating}

\begin{document}

\title{ALP-FINEv1.0: Investigating kilometre-scale super-resolution for bias-corrected climate projections over Switzerland}

\Author[1,2]{Shivanshi}{Asthana}
\Author[1, 2, 3]{Erwan}{Koch}
\Author[4,5]{Sven}{Kotlarski}
\Author[1,2]{Tom}{Beucler}

\affil[1]{Faculty of Geosciences and Environment, University of Lausanne}
\affil[2]{Expertise Centre for Climate Extremes, University of Lausanne}
\affil[3]{Faculty of Business and Economics, University of Lausanne}
\affil[4]{Center for Climate Systems Modelling, ETH Zurich}
\affil[5]{Federal Office of Meteorology and Climatology MeteoSwiss, Zurich-Airport}

\correspondence{Shivanshi Asthana (shivanshi.asthana@unil.ch)}
\runningtitle{ALP-FINEv1.0}

\runningauthor{Shivanshi Asthana}

\received{}
\pubdiscuss{} 
\revised{}
\accepted{}
\published{}

\firstpage{1}
\maketitle

\begin{abstract}

Regional climate models (RCMs) remain too coarse for local impact assessments, while km-scale dynamical ensembles remain expensive to run routinely. Machine-learning super-resolution (SR) could bridge this gap, but SR is mostly evaluated in idealised ``paired'' settings, with coarse inputs derived from fine-scale observations. However, climate projections often require applying SR to bias-corrected (BC) runs with no daily correspondence to observations (``unpaired'' setup). It is unclear what BC, SR and their interaction each contribute, and how the result compares with gridwise BC methods. Our ALP-FINEv1.0 framework separates the two: BC of RCM projections at their native $\sim$12\,km resolution, followed by SR trained on 1\,km  MeteoSwiss Spatial Analysis. For daily temperature and precipitation over Switzerland, we demonstrate our approach using three BC methods in combination with a deterministic U-Net and two generative SR models (residual diffusion and full-field conditional flow matching). We apply this BC+SR approach to three CMIP6 EUROCORDEX RCM simulations (SSP3-7.0), and undertake evaluation in both setups using a nine-year independent test set (2015--2023). While in the ``paired'' setting, SR models outperform interpolation, the relative performance depends on the BC method in the ``unpaired’’ setup, with univariate BC providing the most robust inputs to SR models. ``Paired'' benchmarks are thus an incomplete test of SR for climate projections, for which testing robustness to bias-corrected inputs, not only to warming, should become the standard. On trend preservation, all BC--SR chains stay within $\sim$ 0.1\,$^\circ$C of  warming simulated by the RCM, whereas precipitation changes are largely affected by the BC method. Overall, combining univariate BC with SR offers an affordable route to km-scale projections where well-tuned km-scale dynamical ensembles remain unavailable.

\end{abstract}

\section{Introduction}  

Local impact assessments require high resolution projections of key variables such as temperature and precipitation. At the global scale, such projections are obtained from general circulation models (GCMs), such as those of the sixth phase of the Coupled Model Intercomparison Project (CMIP6; \citealp{eyring2016overview}), which typically run at atmospheric spatial resolution of 80--200\,km. Hence, they cannot resolve complex terrain of mountain regions where observed climate changes vary with elevation in region-specific ways \citep{pepin2022climate,rajczak2013projections}, and must parameterise unresolved processes such as storms, clouds and their coupling with small-scale circulation \citep{randall2003breaking,bony2015clouds}. To narrow the scale gap, GCMs are dynamically downscaled with regional climate models (RCMs) such as under the COordinated Regional climate Downscaling EXperiment (CORDEX), with typical target spatial resolutions of 12.5\,km \citep{cordex2025experiment}. Km-scale models, which are also advancing rapidly \citep{klocke2025computing}, further resolve this complexity, with added value dependent being region, variable and metric dependent \citep{poujol2025largest}. However, reliable projections of extremes require large ensembles \citep{fischer2013robust}, which remain computationally prohibitive\citep{hourdin2017art}.

Empirical downscaling, encompassing both statistical and machine-learning (ML) methods, is orders of magnitude cheaper, and can potentially substitute the last step in going from RCM to km-scale by either learning the mapping between GCM/RCM simulations (emulation) or from observations \citep{rampal2024enhancing}. RCM emulators have been used to downscale large GCM ensembles\citep{doury2023regional,lewis2025generative,rampal2026downscaling}, however require costly training targets (dynamical ensembles) to be readily available over a domain \citep{addison2026machine}, whose biases the emulator then also reproduces. Observationally-trained downscaling avoids these limitations where high-resolution regional analyses are available. However, as expected, it is not guaranteed to capture climate change trends \citep[][Box~10.2]{maraun2018statistical}, assuming the model trends are correct.

To better understand the trade-off of using observationally-trained downscaling to reach the km scale resolution on climate timescales, we here calibrate two components on gridded km-scale observations, namely super-resolution (SR) and distributional bias correction (BC). First, SR, a deep-learning technique developed in computer vision \citep{wang2020deep} and now routinely used for weather/climate applications \citep[e.g.][]{vandal2017deepsd,rampal2024enhancing}, predicts fine-scale fields from their coarse version (``paired'' setup), often complemented by static predictors such as topography. Notably, SR cannot correct predictor biases \citep[][Sec.~10.1]{maraun2018statistical}. Hence, this needs to be addressed by BC \citep[e.g.][]{berg2012bias,dhawan2024comprehensive}. As free-running simulations are asynchronous with observations (``unpaired'' setup), BC techniques are used to match long-term distribution. For instance, empirical quantile mapping (EQM) maps each simulated to observed quantile of the distributions \citep{maraun2016bias}. While univariate methods corrects each variable separately, multivariate BC adjusts the dependence between variables in space and/or time \citep{vrac2015multivariate,franccois2020multivariate}. BC can be applied at the RCM native resolution (``coarse BC'') or after interpolating the output to the grid of higher-resolution target (``fine-scale BC''), in which case it also acts as a simultaneous downscaling step \citep[][Sec.~12.7]{maraun2018statistical}.

SR models are mostly trained and evaluated in ``paired'' setup, allowing for pointwise scores (such as the mean absolute error (MAE) or continuous ranked probability score (CRPS)) to be computed frame-wise (day-by-day), similar to perfect-predictor experiments that take their coarse predictors from reanalyses \citep{maraun2015value,gutierrez2019intercomparison,hernanz2022evaluation}. In this setup, SR has progressed to generative models. Deterministic models such as the U-Net \citep{ronneberger2015u} are usually trained to minimise pixel-wise errors, which smoothes fine-scale variability \citep{singh2026comprehensive}. Generative models go one step further by sampling plausible coarse-conditioned fine-scale fields. Generative adversarial networks (GANs; \citealp{goodfellow2020generative}) have previously been used to super-resolve precipitation \citep{harris2022generative,murukesh2024downscaling,iotti2025rainscalegan} and produce sharp fields \citep{rampal2025reliable}, but they can be unstable to train \citep{vivekananthan2024comparative}. Diffusion models, both latent \citep{rombach2022high,leinonen2023latent,tomasi2025can,brusaferri2025km} and pixel-based \citep{watt2024generative,toropainen2025diffusion,srivastava2024precipitation,saoulis2025diffusion}, train more stably and have surpassed GANs \citep{dhariwal2021diffusion}, although at the cost of computationally expensive iterative sampling. Particularly, residual diffusion, which generates fine-scale residuals "correcting" a deterministic prediction, has proven effective for km-scale SR \citep{mardani2025residual}. Further, flow matching, recently applied to SR \citep{fotiadis2025adaptive,debeire2026physics}, transports a noise distribution to the target distribution along conditional probability paths, have been shown to train and sample faster than diffusion paths \citep{lipman2022flow}. Their relative performance has thus been established in ``paired'' setup, with either reanalysis \citep{singh2026comprehensive} or emulation \citep{ward2025intercomparison,legasa2026regional,rampal2026cordex}, however on test periods of only a few years \citep[e.g.][]{kumar2021deep}. In the ``unpaired'' setup of climate projections, however, SR receives biased simulations, and may have to extrapolate beyond its training data as documented for climate models in the case of warmer conditions \citep{hernanz2024limitations}. Therefore, whether their relative performance holds in the ``unpaired'' setup remains largely untested.

Notably, SR has been applied directly to raw projections \citep{kovstal2025downscaling,zhang2025cmip6}, but underestimates precipitation and introduces spatial inconsistencies \citep{reddy2025limitation}. Further, SR applied without BC incurs large errors, particularly in the distributional tails \citep{wan2026regional}. Downscaling climate projections thus requires both BC and SR; these two steps can be applied in either order. Fine-scale BC increases resolution first via interpolation, followed by pixel-wise correction, so that its spatial structure is inherited from the interpolated RCM output. This inflates rather than adding spatially coherent sub-grid variability \citep[][Sec.~12.7]{maraun2013bias,maraun2018statistical} and can overestimate spatial correlation \citep{oyama2023deep}. In contrast, coarse BC followed by super resolution avoids this inflation \citep[][Sec.~14.2]{maraun2018statistical}. This strategy is well-established as it underlies the widely-used ``bias correction and spatial disaggregation'' method \citep{wood2004hydrologic} as well as quantile mapping followed by ``stochastic downscaling'' \citep{volosciuk2017combined}. Recent studies use SR for this resolution enhancement \citep[hereafter BC--SR chains;][]{wan2023debias,wan2026regional,lin2023deep,ibrahim2026two}. More recently, joint ML models bias-correct and resolve in a single step, entangling their respective contributions \citep{wang2024multivariate,aich2026conditional}. Compared to quantile mapping, these methods correct local distributions comparably \citep{hess2023deep,aich2026conditional} but better capture spatial dependence \citep{volosciuk2017combined,oyama2023deep} or extremes \citep{aich2026conditional}. Fine-scale quantile mapping thus remains a strong baseline for local distributions, but not for spatial dependence. We therefore follow this strategy of using BC--SR chains for downscaling RCM projections: first, coarse BC brings the distributions close to those of the coarsened observations; second, SR predicts entire fields. Because SR is trained on observational analysis only, the same SR model can downscale any bias-corrected simulation.

To our knowledge, two gaps remain. First, no study has applied the same observationally-trained SR models to RCM projections corrected by several BC methods, essential to evaluating the added value of BC, SR and their interaction. The closest ablations replace generative BC by coarse quantile mapping instead of a single SR model trained on reanalysis \citep{wan2026regional}, or compare one SR model with/without quantile delta mapping on time-synchronous pairs of GCM--reanalysis fields \citep{wang2024multivariate}, while other BC--SR chains report gains over raw model or interpolation only \citep{lin2023deep,ibrahim2026two}. Second, ML downscaling is mostly benchmarked against coarse BC followed by interpolation/spatial disaggregation \citep{vandal2017deepsd,wang2023customized} and rarely against fine-scale quantile mapping, although the latter underlies national scenario products for countries such as  Japan \citep{ishizaki2020evaluation}, Senegal \citep{mbengue2026high} and Switzerland \citep{sorland2020ch2018,feigenwinter2018exploring,fischer2022climate,MeteoSwissETHZurich2025,lorenz2026swiss}. Scenario providers have little evidence on whether ML can complement their operational method for climate timescales, even where they expect ML to open new avenues for climate services \citep[][Sec.~7]{MeteoSwissETHZurich2025}. On the one hand, quantile mapping can inflate relative trends in precipitation extremes \citep{cannon2015bias}, in some cases modifying the simulated changes in mean precipitation by as much as the change itself \citep{maurer2014bias}. For instance, in the Swiss Climate Change Scenarios 2018 ( CH2018 ), this method amplifies or attenuates the simulated warming depending on elevation, without physical explanation \citep{kotlarski2018spatial}. On the other hand, ML downscaling can underestimate future change \citep{doury2023regional,gonzalez2025deep,ward2025intercomparison,rampal2026cordex}, although unsystematically \citep{legasa2023assessing}. Such modifications cannot be verified against observations and are only justified where the simulated change is not credible \citep[][Sec.~12.9]{maraun2018statistical}.

To address these gaps, we introduce ALP-FINEv1.0, a framework that chains coarse BC with observationally-trained SR to downscale daily temperature and precipitation to 1\,km over Switzerland. The framework first bias-corrects three CMIP6-driven RegCM5.0 simulations from the Shared Socioeconomic Pathway SSP3-7.0 \citep{katragkou2024delivering} at $\sim$12\,km with three methods: empirical quantile mapping (EQM; univariate;   \citep{rajczak2016does,feigenwinter2018exploring}; the cumulative distribution function transform (CDF-t; univariate and change preserving;  \citealp{michelangeli2009probabilistic,vrac2012dynamical});  and dynamical optimal transport correction (dOTC; multivariate and trend-preserving; \citealp{robin2019multivariate}). A deterministic U-Net and two generative models (residual diffusion (DDIM) and full-field conditional flow matching (CFM)) are then used to super-resolve these bias-corrected simulations, predicting temperature and precipitation jointly with models trained on paired coarsened ($\sim$12-km) and 1-km fields from MeteoSwiss Spatial Analysis (hereon referred to as OBS for brevity). To isolate the added value of SR, we first evaluate the SR models alone in the ``paired'' setup using deterministic, probabilistic and spectral metrics. We then evaluate the ALP-FINEv1.0 bias corrected and super resolved runs in the ``unpaired'' setup, assessing distributional, spectral, spatial, intervariable and temporal properties. For the ``unpaired'' setup, we use EQM applied at 1\,km (``fine-scale EQM'') as a methodological baseline, closely mimicking the operational used for the Swiss Climate Change Scenarios  \citep{MeteoSwissETHZurich2025} (CH2025). Finally, we quantify how the BC--SR chains modify the end-of-century change signals. 

Section~2 briefly discusses the datasets, followed by Sec.~3 containing the framework and a brief on evaluation metrics. Sec.~4 presents the results, Sec.~5 discusses the key themes, and we conclude with Sec.~6.

\section{Datasets and preprocessing}
\label{subsec:spatial_analysis}
\subsection{Reference dataset for training and evaluating ``paired'' super resolution: MeteoSwiss Spatial Analysis (OBS)}. 
We train all models in the ``paired'' setup using the OBS dataset, spanning 1971–-2023. The data is freely available via the Open Data Portal (OGD) \footnote{\url{https://www.meteoswiss.admin.ch/services-and-publications/service/open-data.html}}. 

\begin{figure}[!htbp]
    \centering
    \includegraphics[width=1.00\textwidth]{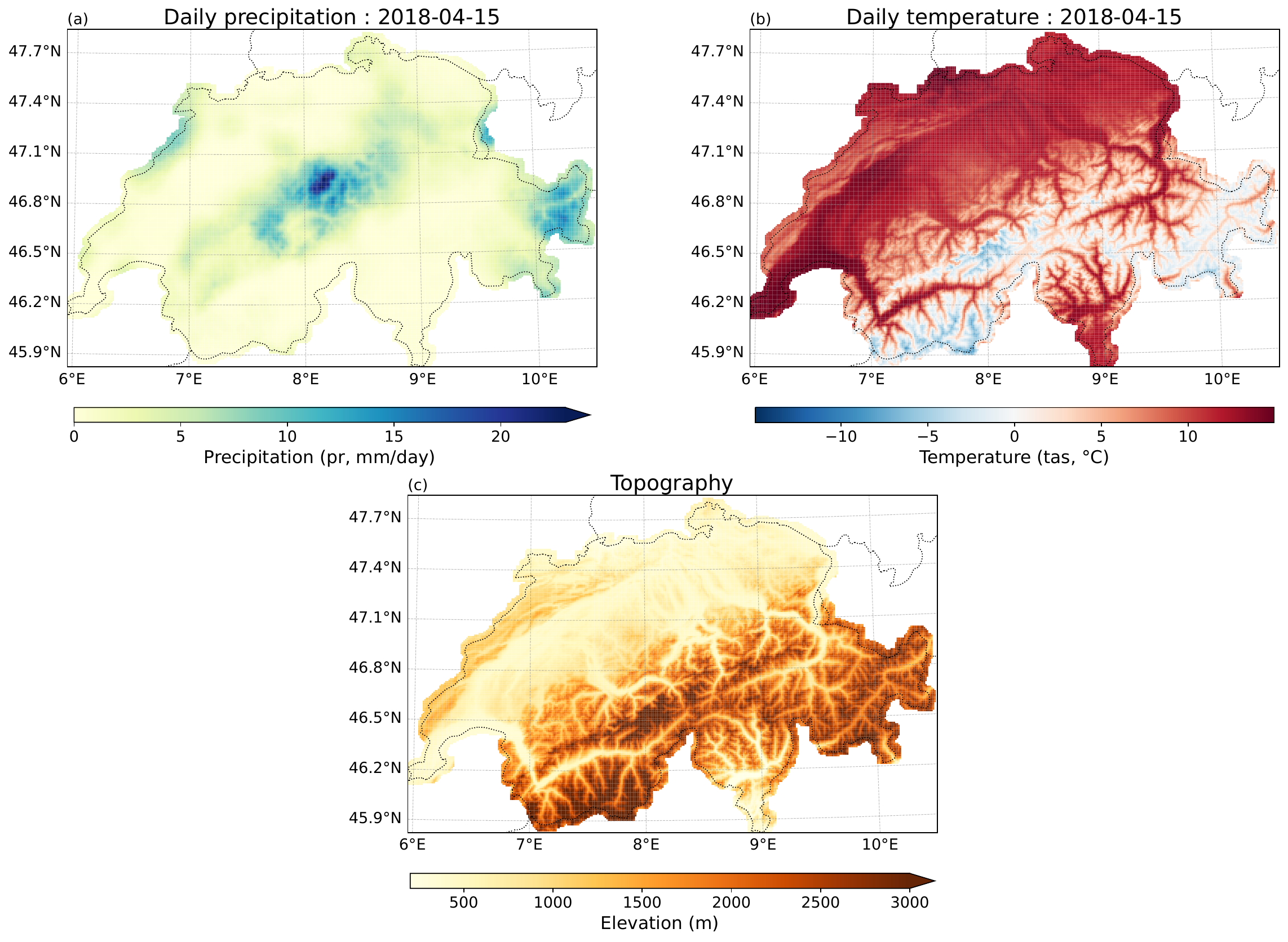}
    \caption{Spatial domain and variables illustrated using a randomly selected frame from the reference dataset (OBS) used in this study. This OBS dataset has been used to train the SR models in the ``paired'' setup.}
    \label{fig:Spatial_Domain}
\end{figure}

This dataset is widely used for climate downscaling, monitoring, modelling, climate related economic analyses and agricultural modelling.  The data values were estimated statistically from weather station measurements and can be understood as "pseudo observations" of the pixel-wise conditions. We use two variables, namely "TabsD"  (daily 2m Temperature (\(tas\)), in °C) and "RhiresD" (daily Precipitation (pr), in mm/day). The dataset has a nominal spatial resolution of $\sim$ 1 kilometre. The dimension of each frame (daily field) is 240 (Eastings) x 370 (Northings). Additionally, topography is used as the sole static predictor. For consistency, we use the same digital elevation model (DEM) as used to produce the OBS gridded fields, available on the Swiss (CH1903+) grid. The spatial domain for ALP-FINEv1.0 is presented in Fig. \ref{fig:Spatial_Domain}. 

\subsection{Dynamical model chains from EUROCORDEX CMIP6 : RegCM5.0}
\label{subsec:EUR_11}

We  bias correct and super resolve three runs from a single RCM (RegCM5.0) belonging to the CMIP6 EURO-CORDEX ensemble (\cite{katragkou2024delivering}; \cite{diez2026urban}) (EUR-11, listed in Table \ref{tab:model_chains_RCM}). These three runs have been driven by three separate GCMs namely EC-Earth3-Veg with varying horizontal resolutions (0.7° × 0.7°), MPI-ESM1-2-HR (0.94° × 0.94°), and NorESM2-MM (0.9° × 0.9°) respectively \citep{nguyen2024selecting}. This setup has been chosen both for reasons of computational feasibility as well as to evaluate the ALP-FINEv1.0 framework before broader application to a multi-model RCM ensemble. All runs assume historic greenhouse gas concentrations until 2014 and forcing according to the SSP3-70 scenario from 2015 onward \citep{o2016scenario}. SSP3-70 refers to the “regional rivalry” scenario, which is the upper-middle part of the full range of scenarios (\cite{kriegler2014new}; \cite{o2016scenario}; \cite{riahi2017shared}), corresponding to a radiative forcing of 7 W/m² by 2100. We use simulation data for the overlapping time period 1981-2023 (till 2099 only for trends). 
\begin{table}[ht]
\centering
\begin{tabular}{lp{5cm}p{5cm}}
\hline
SSP3-70 GCM--RCM chain  & RegCM5.0 Member & Temporal extent used for the study\\
\hline
EC-Earth3-Veg-RegCM5-0 & r1i1p1  & 1981-2010 (historical); 2015-2099 (projection)   \\
MPI-ESM1-2-HR-ICTP-RegCM5-0 & r1i1p1 & 1981-2010 (historical); 2015-2099 (projection)  \\
NorESM2-MM-ICTP-RegCM5-0 & r1i1p1 & 1981-2010 (historical); 2015-2099 (projection) \\
\hline
\end{tabular}
\vspace{1.0cm} 
\caption{CORDEX CMIP6 EUR 11 model chains from RegCM5.0 RCM used in the study.}
\label{tab:model_chains_RCM}
\end{table}

\subsection{Temporal data splits}
\label{subsec:splits}
In line with previous studies on both bias correction \citep{franccois2020multivariate} and ML \citep{furtadostandards2025}, we use chronological data splits. We distinguish between training (1971--2004), validation (2005--2014) and test (2015--2023) periods. For BC, we use a calibration period (1981--2010) within the historical period. Its later start relative to the SR training period reflects the availability of the RCM simulations. Within the projection period, we distinguish between the test period (2015--2023), common to both setups, and the post-test projection period (2024--2099), for which OBS are unavailable. These splits balance the need for sufficient training and calibration data with a fair evaluation of ALP-FINEv1.0 over a test period approaching a decadal timescale. OBS from the test period are withheld from SR training and validation as well as BC calibration. The resulting temporal splits are given in Table~\ref{tab:Split_analysis}. We acknowledge that a test period of nine years is suboptimal for the ``unpaired'' setup, as internal climate variability may considerably affect the evaluation.

For training the ML models, we transform the \(pr\) fields with log scaling, followed by z-score standardisation. For \(tas\), we use only z-score standardisation (see Appendix Sect.~\ref{sec:standardation}).

\begin{table}[ht]
\centering
\normalsize
\begin{tabular}{lp{6cm}p{6cm}}
\hline
Component & Dataset(s) & Temporal splits \\
\hline
SR (paired)
& MeteoSwiss spatial analysis (OBS)
& Training (1971--2004);
validation (2005--2014);
test (2015--2023) \\
BC (unpaired) & OBS and RegCM5.0 EUR-11 CMIP6 simulations & Calibration (1981--2010);
test (2015--2023); post-test projection (2024--2099) \\
BC--SR (unpaired)
& Bias-corrected RegCM5.0 simulations
& Test (2015--2023);
post-test projection (2024--2099) \\
\hline
\end{tabular}
\vspace{1.0cm}
\caption{Temporal data splits for the SR, BC and BC--SR pipelines of ALP-FINEv1.0. All components share a common independent test period (2015--2023). The BC calibration period is a subset of the historical period, whereas the test and post-test projection periods together span the RCM projection period (2015--2099).}
\label{tab:Split_analysis}
\end{table}

\section{Workflow and Methods}

\begin{figure}[!htbp]
\makebox[\linewidth][c]{
  \includegraphics[width=1.05\linewidth]{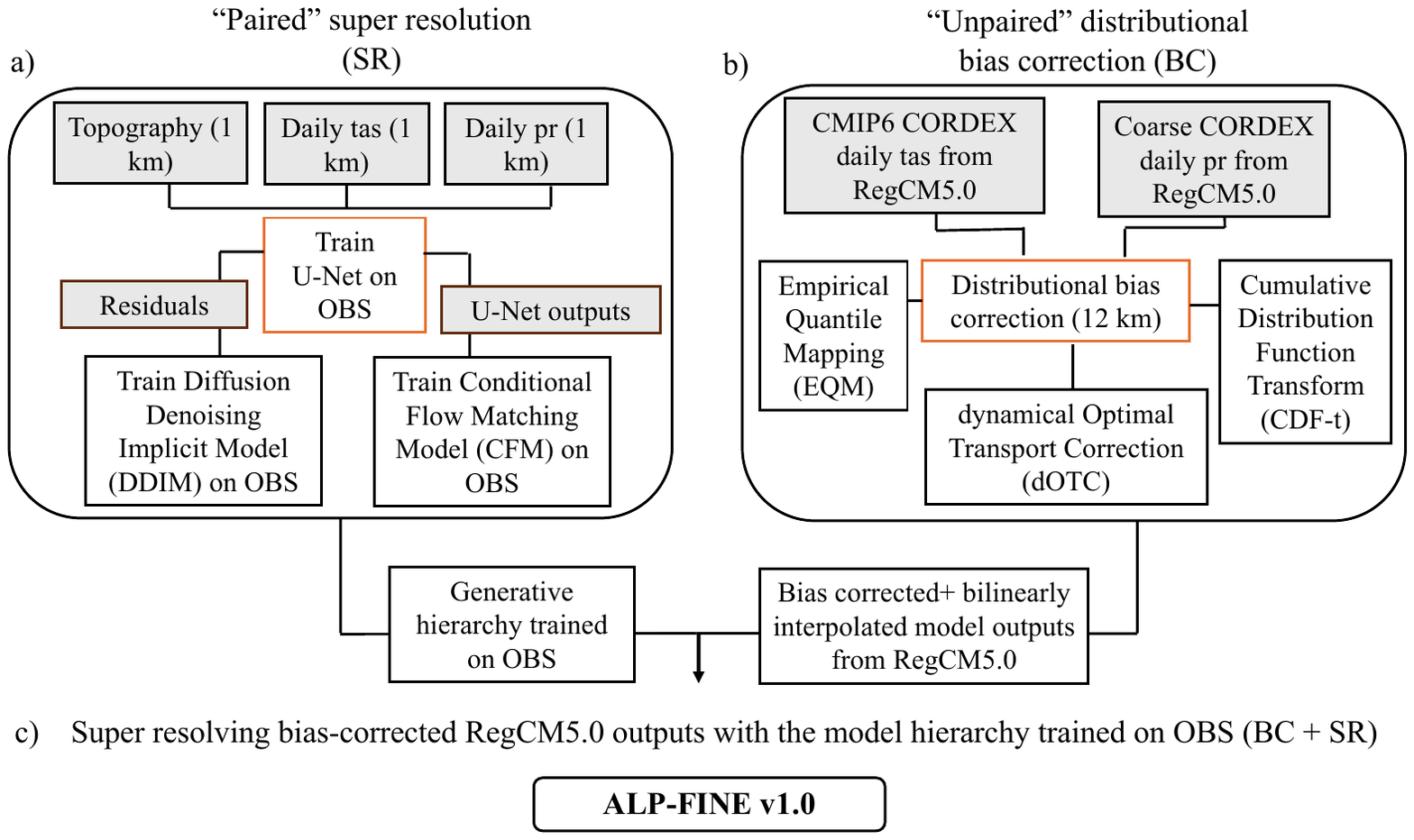}%
}
\caption{The ALP-FINEv1.0 workflow. a) We train the ML models in a "paired" setup for image-to-image super resolution (SR) for \(tas\) and \(pr\) in a multichannel format; b) RegCM5.0 outputs are bias corrected pixel-wise using three BC methods; c) finally, the SR hierarchy from a) is used to super resolve bias corrected outputs from b) to obtain final downscaled ensemble.}
\label{fig:workflow}
\end{figure}

The workflow of ALP-FINEv1.0 has been summarised in Fig. \ref{fig:workflow}.  

Panel (a) lays down the workflow of the "paired" SR pipeline. We downsample daily OBS \(tas\) and \(pr\) fields using spatial block averaging using a block size of B= 12 (see appendix section \ref {sec:standardation}) to 20 (Eastings) $\times$ 30 (Northings) from 240 (Eastings) $\times$ 370 (Northings)). The downsampled frames were then interpolated back to the target grid using bilinear interpolation, with bicubic interpolation only retained as an additional baseline for ``paired'' evaluation. The bilinearly interpolated frames are used to train the ML models, along with topography as the static variable. The deterministic U-Net with skip connections is the base architecture (detailed architecture is explained in appendix section \ref{subsec:U-Net}, with only a brief description in section \ref{subsubsec:UNet_main_description} for brevity). We test two different generative architectures (detailed architecture is explained in appendix section \ref{sec:SR_architectures}, with only a brief description in section \ref{subsubsec:generative} for brevity) namely the residual Diffusion Denoising Implicit Model (DDIM), and full-field Conditional Flow Matching (CFM). Note that this choice is driven by the residual diffusion approach having been documented to be more skilful \citep{tomasi2025can}, and the need for testing one full-field and one residual method for testing the framework. We refer to this entire setup as "paired", entirely trained for image-to-image super resolution (SR) on OBS. All models have been trained in a multi-channel format, rather than training separate model for each variable.

Panel (b) lays down the methods used in the distributional bias correction pipeline (BC) on RCM outputs from RegCM5.0. We apply the three BC methods (described in section \ref{subsec:BC}, with a detailed description also in appendix section \ref{sec:appendix_bc} for brevity)  at native resolution ($\sim$ 12 kms) pixel-wise with the upsampled OBS dataset namely Empirical Quantile Mapping (EQM), Cumulative Distribution Function Transform (CDF-t) and dynamical Optimal Transport Correction (dOTC) using 1981--2010 as the reference/calibration period and 2015-2099 as the correction period. We apply CDF-t and dOTC with the SBCK package\footnote{\url{https://github.com/yrobink/SBCK}} and EQM with the additive approach (Appendix~\ref{subsubsec:bc_eqm}), calibrated over a sliding window of $\pm 45$ days centered on each day of the year (doy) to avoid artificial discontinuities associated with seasonal correction \citep{smitha2018improved, kotlarski2018spatial,pierce2015improved, maurer2014bias}. We refer to this as the ``unpaired'' setup, as there only exists a distributional correspondence.

Finally, we obtain ALP-FINEv1.0 downscaled runs (Panel (c)) by using ML  hierarchy to super resolve bias corrected runs. As previously stated in Section \ref{subsec:splits}, we use a nine-year test set (2015-2023) for both ``paired'' and ``unpaired'' evaluation. For the latter, we include ``fine-scale EQM'' as the methodological baseline, operationally used as a simultaneous bias adjustment and downscaling method to construct the latest edition of the Swiss Climate Change Scenarios (CH2025, \citep{MeteoSwissETHZurich2025}. For obtaining this, we first bilinearly interpolate all RegCM5.0 runs to 1 km (target resolution), followed by pixel-wise BC using EQM \citep{rajczak2016does, feigenwinter2018exploring, CH2018} using the exact same approach as laid down in appendix section \ref{subsubsec:bc_eqm} for EQM at coarse resolution. Note that in general, all BC methods can be customised based on variable and use case, and hence can be applied to the full spatial field or spatiotemporally instead of pixel-wise as is the case here. Pixel-wise BC has been used in this study keeping in mind the need for comparison with ``fine-scale'' EQM, the operational method for Switzerland.

The following section briefly summarise the ML models and BC methods used in this study. For brevity, a detailed description of ML architectures and BC methods as applied here can be found in appendix sections \ref{sec:SR_architectures}  and \ref{sec:appendix_bc} respectively.

\subsection{Image-to-image super resolution (SR) in the ``paired'' setup}
\label{subsec:SR}

\subsubsection{Deterministic U-Net with skip connections}
\label{subsubsec:UNet_main_description}

A U-Net \citep{ronneberger2015u} is a fully convolutional encoder-decoder architecture for pixel-wise regression. We use a multi-channel U-Net with skip connections as the base architecture, adapted from \cite{tomasi2025can} for multi-channel inputs and outputs, which itself has been derived from LDCast \citep{zhuang2025ladcast}. Our U-Net learns a multi-channel "paired" mapping between bilinearly interpolated and standardised 1 km input and the target 1 km OBS \(tas\) and \(pr\) fields. The skip connections preserve fine-scale spatial details by concatenating corresponding encoder features to the decoder at the matching resolution, correcting the details missing in the bilinear baseline. For training, we use channel-wise averaged Mean Squared Error (MSE) loss, with the Adam optimizer, a batch size of 32.  The ReduceLROnPlateau scheduler \citep{loshchilov2017decoupled} with a reduction factor of 0.50 and patience of 3 epochs has been used to train the model. We used early stopping after 10 epochs of no improvement. See appendix section \ref{subsec:U-Net} for a detailed description.

\subsubsection{Generative approaches : Residual Diffusion (DDIM) and full-field Conditional Flow Matching (CFM)}
\label{subsubsec:generative}

\begin{figure}[!ht]
    \centering
    \normalsize
    \includegraphics[width=1.00\textwidth]{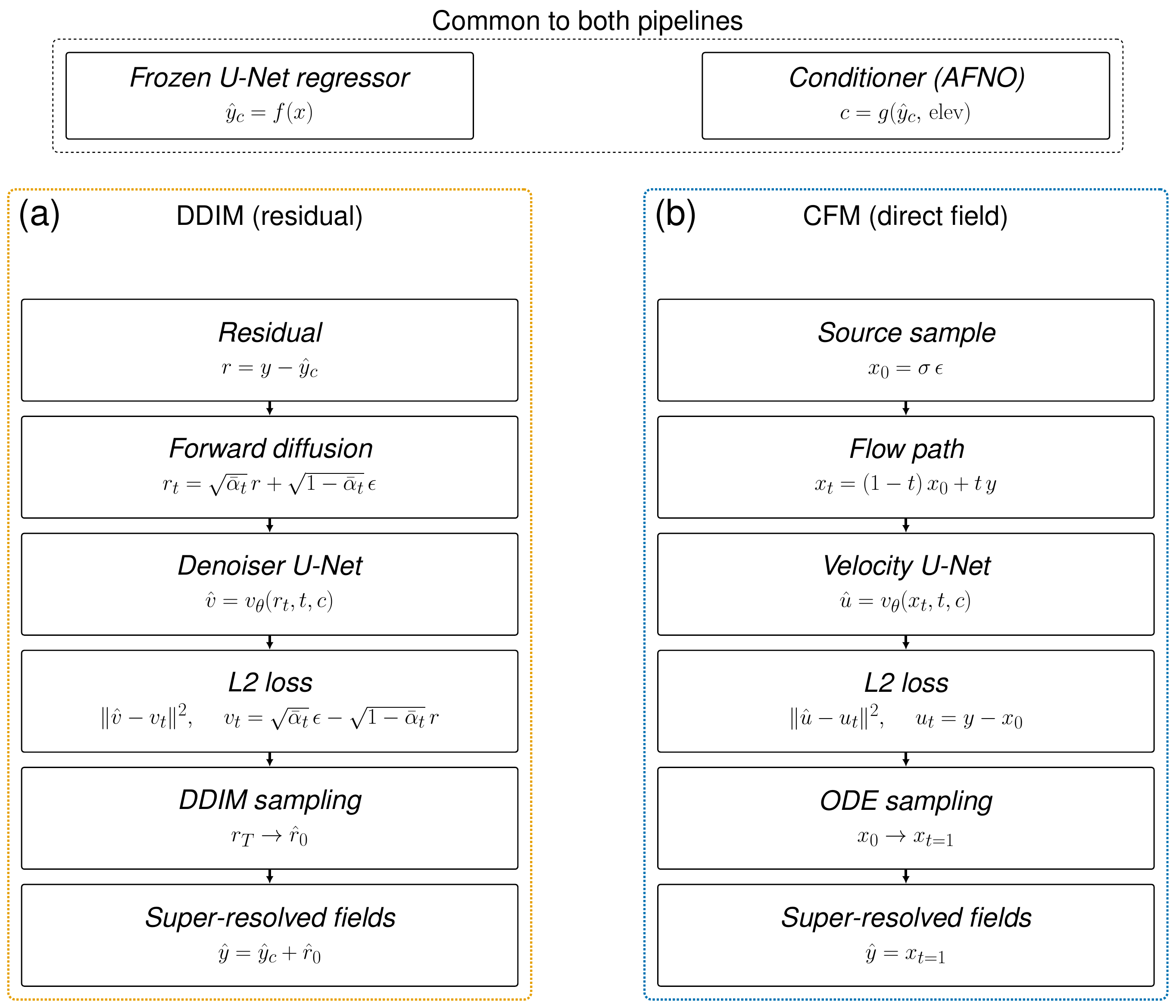}
    \caption{Training/sampling workflow for both types of generative approaches. Both have two common components. First, The same frozen U-Net regressor maps the bilinearly interpolated coarse input $x$ to a corrected baseline field $\hat{y}_c = f(x)$. Second, the identical Adaptive Fourier Neural Operator (AFNO)-based conditioner encodes the U-Net prediction along with topography into multi-scale spatial context based on the approach from \cite{tomasi2025can}. The DDIM (Panel (a)) then targets the residual $r = y - \hat{y}_c$ between the ground truth $y$ and the estimated conditional mean field. The full-field CFM (Panel (b)) instead learns a continuous time-dependent velocity field $v_\theta(x_t,t,c)$ between a noise source $x_0$ sampled from a Gaussian distribution and the ground-truth $y_{\mathrm{gt}}$. Both are trained on the L2 loss, predicting the linear combination of residual noise and the original residual field in (a) with DDIM and the conditional velocity field in (b) with CFM.}
    \label{fig:architecture_generative}
\end{figure}

Generative models instead learn the distribution of fine-scale fields compatible with a given coarse input, and sample from it. With the aim of  using state-of-the-art generative approaches for ensemble generation, we train two such architectures, one predicting the residual and another predicting the full field, namely the residual Denoising Diffusion Implicit Models (\cite{tomasi2025can}; \cite{song2020denoising}) (DDIM) and full-field Conditional Flow Matching (CFM) (\cite{lipman2022flow}; \cite{tong2023improving}) respectively. Fig. \ref{fig:architecture_generative} lays down the workflow for training and inference for both SR pipelines. In both cases, the same generative U-Net backbone has been used with slight modifications as both the denoising U-Net for residual DDIM as well as U-Net predicting the conditional velocity field for the CFM. For comparability between the two approaches, both the models are conditioned using the same conditioner architecture (an adapted version of \cite{tomasi2025can}, as laid down in appendix section \ref{subsec:conditioner}). The workflow highlighting the similarity/differences in training of both generative approaches has been laid down in Fig. \ref{fig:architecture_generative}.

Panel (a) outlines the DDIM workflow. We train the DDIM using the state-of-the-art ``residual diffusion'' approach (\cite{mardani2025residual}; \cite{tomasi2025can}). The architecture is composed of a conditioner and a denoising U-Net backbone for multi-channel conditioning, training and inference. The model targets the residuals between the ground truth $y$ and the field predicted by the frozen U-Net. We use a cosine variance schedule with 1,000 noising steps, and train with the AdamW optimiser and channel-averaged L2 loss. At inference, to keep the framework computationally viable for climate timescales, we use the non-Markovian DDIM sampler (\cite{song2020denoising};\cite{tomasi2025can}; \cite{ho2020denoising}), uses only an evenly spaced subset of the 1,000 steps. Further, in accordance with established practice (\cite{salimans2022progressive}; \cite{arruda2025diffusion}; \cite{tomasi2025can}), we use $v$-parameterisation, predicting a linear combination of noise and the initial residual field. At inference, the residuals are added back to the U-Net prediction  to obtain different samples per  using different random seeds. 

The second generative architecture is the full-field conditional flow matching ( CFM ) approach, which predicts the full target field. The generative U-Net backbone in the CFM case is trained to predict the conditional velocity field $u_t=y-x_0$, which moves a sample along a straight line path (linear interpolant) between  $x_0\sim\mathcal{N}(0,I)$ (Gaussian noise) and target $y$. To implement this flow matching objective, we use the \textit{ConditionalFlowMatcher} class of the \textit{torchcfm} library \citep{tong2024improving}. We set the standard deviation of the Gaussian noise added around each path to $\sigma=10^{-9}$, so that the training paths are straight lines, as in the optimal-transport paths of \citet{lipman2022flow} with vanishing minimum noise. At inference, we integrate the learned velocity field from noise to a sample of $y$ with a fourth-order Runge--Kutta (RK4) solver, using the \textit{odeint} routine of the \textit{torchdiffeq} library \citep{chen2018neural}. For more details on the architecture, refer to appendix section \ref{subsec:denoiser}.  

 Both the generative models have been trained conditionally by concatenating multi-channel context with the identical context conditioner architecture. The same has been repurposed from \citep{tomasi2025can} to encode U-Net predicted \(pr\) and \(tas\) fields along with topography. The two feature maps are fused and passed through a short 3-stage multi-scale cascade. This yields context features at three different spatial resolutions, supplied to the corresponding levels of the U-Net backbone. This conditioner is trained jointly with the generative architecture. The details of the conditioner architecture can be found in the appendix section \ref{subsec:conditioner}. 

We evaluate all baselines and ML models on the nine-year test set in the ``paired'' setup with frame-wise metrics primarily assessing the image quality of fields. For establishing close comparability between the two approaches, we retain the identical L2 loss, conditioner, early stopping criteria, optimiser, learning rate, batch size, patience and learning rate scheduler. All ML models  were trained, validated, and tested on the full Swiss spatial domain, without patch-wise training for reasons of computational feasibility. We use PyTorch Lightning\footnote{\url{https://github.com/lightning-ai/pytorch-lightning}} with Hydra configuration manager\footnote{\url{https://github.com/ashleve/lightning-hydra-template}} for conducting and logging experiments.

\subsection{Distributional bias correction (BC)}
\label{subsec:BC}

Before super resolving RCM outputs using the best performing hierarchy of models in the "paired" setup, we first correct long-term distributional biases. We select three bias correction (BC) methods and apply them pixel-wise. 

The first two approaches, EQM and CDF-t are univariate. \cite{ivanov2017assessing} consider the balance between performance, computational cost, applicability, and ease of implementation, and demonstrate that EQM substantially reduces biases in raw simulations, with superior skill over simpler methods such as mean bias adjustment. We apply pixel-wise EQM, univariately and to each model run individually. The CDF-t method is univariate, and further accounts for the shape of the CDF between and correction periods by using quantile mapping against the estimated "future" observations. Hence, it allows for evolution of model dynamics (\cite{michelangeli2009probabilistic}; \cite{vrac2012dynamical}). Lastly, the dynamical Optimal Transport Correction (dOTC) approach is both bi/multivariate as well as change preserving as it is based on copula non-stationarity \citep{robin2019multivariate}. It has been shown to take into account the intervariable dependence (\cite{wasko2021incorporating}; \cite{franccois2020multivariate}), by learning a multidimensional "transport plan" between present and future periods. dOTC also does not assume an underlying Gaussian structure, which is especially relevant for precipitation \citep{franccois2020multivariate}. All model outputs are corrected over the full Swiss domain using these three methods at their native resolution (EUR-11, $\sim$ 12 km), as it has been documented to prevent artefacts such as overestimated extremes and over corrected drizzle in areal means \citep{maraun2013bias}. 

Further, as the methodological baseline for the ``unpaired'' setup, all model runs were first bilinearly interpolated to target resolution ($\sim$ 1 km) and then bias corrected pixel-wise using EQM univariately per model run. This is the ``fine-scale EQM''baseline. 

A full description of commonly used BC methods, their advantages and pitfalls have already been documented in \cite{franccois2020multivariate}. However, their detailed application in this for reasons of conciseness has also been described briefly in appendix section \ref{sec:appendix_bc}.

\subsection{Compute}
\label{subsec:compute}

Generative sampling from ML models is costly. Hence, we conducted sensitivity experiments on single randomly selected year from the validation set (2012) for obtaining the optimum number of sampling steps as well as number of samples (see Fig ~S3 from supplementary information accompanying the manuscript). For DDIM sampling, $\eta = 0$ has been used for a deterministic trajectory \citep{song2020denoising}. We compute the Continuous Ranked Probability Score (CRPS, see appendix section \ref{subsubsec:crps}) to test different combinations of sampling steps and counts on a single randomly selected year from the validation set (2012). Finally, we choose the configuration that generates 10 samples using 30 denoising steps with the DDIM and 10 integration steps with the CFM respectively. For inter-sample variability, we assign a unique random seed to each of the 10 different samples per timestep. Even though we use the CRPS for this experiment keeping in mind the importance of distributional fidelity, it is worth mentioning that this tradeoff is expected to be metric-dependent, and the optimal configuration is subject to change accordingly.

\begin{table}[t]
    \centering
    \normalsize
    \caption{Computational estimations for SR and BC pipelines. Per-epoch training times reported for ML models should be treated as approximations due to cluster dependencies. ML inference is the total time reported for a 9-year testing period. All metrics for BC correspond to a single CORDEX simulation. Further, BC training time is the time to derive the correction function from the reference period (1981-2010), while the inference time is the time for applying this function to a single run over the full projection period (2015–2099).}
    \label{tab:Compute}

    \begin{tabular}{@{}llccc@{}}
        & & \multicolumn{2}{c}{Total runtime (min)} & \\
        Pipeline & Device & Training & Inference & Simulated Years Per Day \\
        \multicolumn{5}{@{}l}{\textbf{Super-Resolution (SR)}}\\
        Bilinear interpolation & AMD Zen2/3 CPU & $\approx 0.60$ & $\approx 0.11$ & $\approx 106{,}000$ \\
        Bicubic interpolation  & AMD Zen2/3 CPU & $\approx 0.80$ & $\approx 0.12$ & $\approx 95{,}360$ \\
        U-Net                & Quadro RTX 8000 GPU & $\approx 7$ (per epoch)  & $\approx 0.20$ & $\approx 58{,}000$ \\
        DDIM               & Quadro RTX 8000 GPU & $\approx 146$ (per epoch) & $\approx 480$  & $\approx 24$ \\
        CFM                 &  Quadro RTX 8000 GPU & $\approx 144$ (per epoch) & $\approx 440$  & $\approx 26$ \\
        \multicolumn{5}{@{}l}{\textbf{Bias-Correction (BC)}}\\
        Coarse-EQM                   & AMD Zen2/3 CPU & $\approx 4$   & $\approx 1$   & $\approx 122{,}400$ \\
        Coarse-CDFt                  & AMD Zen2/3 CPU & $\approx 13$  & $\approx 2$   & $\approx 61{,}200$ \\
        Coarse-dOTC                  & AMD Zen2/3 CPU & $\approx 260$ & $\approx 12$  & $\approx 10{,}200$ \\
        Fine-scale EQM & AMD Zen2/3 CPU & $\approx 70$  & $\approx 20$  & $\approx 6{,}120$ \\
        \label{tab:compute}
    \end{tabular}
\end{table}

The total compute time for training and inference across all steps in the ALP-FINEv1.0 are roughly estimated and documented in Table \ref{tab:compute}. Simulated Years per Day (SYPD) quantifies the number of downscaled years per 24-hour time period, and can be written as,

\begin{equation}
{\text{SYPD} = \frac{\text{Number of Simulated Years}}{\text{Wall-Clock Time (in seconds)}} \times 86{,}400}.
\label{eq:SYPD}
\end{equation}

All runtimes are rounded-up totals over both variables. Reported times for the bicubic and bilinear baselines include only processing of their respective splits. Owing to parallelisation being cluster and node dependent, the cumulative CPU/GPU worker times exceeds total wall-clock times mentioned. This is because all reported computational costs depend on the specific hardware and software configurations, limiting strict normalisation and comparability \citep{rampal2026cordex}.

\subsection{Evaluation metrics}
\label{subsec:metrics}
We evaluate the entire framework for ALP-FINEv1.0 using a multi-metric evaluation framework designed to assess the downscaled fields in both setups. In the ``paired'' setup, a pointwise/ frame-wise assessment is performed. However, in the ``unpaired'' setup, as the free-running RCM simulations and OBS have no daily correspondence, the evaluation involves comparison of the statistical, temporal, spatial, and intervariable properties.

\subsubsection{Paired evaluation}
\label{subsubsec:metrics_paired}
In the ``paired'' setup, the bilinear and bicubic interpolation baselines, the deterministic U-Net, and the two generative models (DDIM and CFM) are evaluated against the corresponding OBS target  for each of the 3,287 days in the test period. 

Six metrics assess complementary aspects of the reconstructed fields. The Mean Absolute Error (MAE) and Root Mean Squared Error (RMSE) quantify pointwise reconstruction errors, with RMSE assigning greater weight to larger errors. The Structural Similarity Index Measure (SSIM) evaluates similarities in local intensity, contrast, and spatial structure. The Continuous Ranked Probability Score (CRPS) evaluates the agreement between the predicted distribution and the corresponding observed value, jointly accounting for predictive accuracy and ensemble dispersion. The Radially Averaged Log-Spectral Distance (RALSD) measures differences between the spatial power spectra of predicted and observed fields, assessing whether spatial variance is distributed across wavelengths consistently. The Probability Integral Transform Distance (PITD) quantifies the discrepancy between the empirical distribution of PIT values and the uniform distribution expected for a probabilistically calibrated ensemble. For the generative models, all metrics are calculated for each generated sample and day, except for inherently ensemble-based metrics such as CRPS and PITD. The resulting scores are then averaged over the generated samples for the entire test period. These summary metrics are further complemented by visual diagnostics of marginal distributions and spatial power spectra. The mathematical details these metrics are provided in Appendix~\ref{subsec:SR_Metrics}.

\subsubsection{Unpaired evaluation}
\label{subsubsec:metrics_unpaired}

In the ``unpaired'' setup, the downscaled RCM simulations are compared with OBS again over the overlapping and independent 2015--2023 test period. However, since the simulated and observed daily fields are not paired frame-wise, the evaluation is distributional. Differences in temporal means are assessed using the absolute Ensemble Mean Bias Error (MBE), calculated at each grid cell from the ensemble-mean fields. The Perkins Skill Score (PSS) quantifies the overlap between two probability distributions. Spectral agreement is evaluated using RALSD. In this setup, the daily Radially Averaged Power Spectral Densities are first averaged over time separately for the simulations and OBS, and RALSD is then calculated between the resulting climatological time averaged spectra. Temporal persistence is evaluated using the absolute difference in lag-one temporal autocorrelation, ($|\Delta\mathrm{ACF}|$). Because the daily samples generated by the stochastic SR models are independent, lag-one autocorrelations are calculated at each grid cell from the deseasonalised ensemble mean daily time series, separately for each GCM-driven run. Intervariable dependence in time is assessed pixel-wise using Spearman's rank correlation between the daily \(tas\) and \(pr\) fields.

In addition to pixel-wise metrics,  we also use two additional diagnostics to examine spatial dependence without requiring temporally paired fields. Spatial univariate dependence is assessed separately for \(tas\) and \(pr\) using daily spatial rank-autocorrelation coefficients. The coefficients are computed from pairs of grid cells grouped into predefined distance bins. Their distributions across days and model realisations characterise both the typical strength and the day-to-day variability of spatial dependence at each spatial lag. For precipitation, only pairs for which both grid-cell values exceed the wet-day threshold of \(1\,\mathrm{mm\,day^{-1}}\) are retained. Further, we also assess the spatial intervariable dependence by calculating, for each day and model realisation, Spearman's rank correlation between the \(tas\) and \(pr\) fields across all valid grid cells. The resulting distribution characterises the typical strength and day-to-day variability of the spatial association between temperature and precipitation. Note that this diagnostic differs from temporal intervariable dependence : the temporal metric calculates the \(tas\)--\(pr\) correlation across days at each grid cell, whereas the spatial metric calculates it across grid cells within each daily field.

Finally, we assess preservation of the RegCM5.0 change signal by comparing the 2070--2099 and 1981--2010 climatologies. While changes in \(tas\)  expressed as absolute differences, changes in \(pr\) are expressed relative to climatology (1981--2010). Full mathematical details and definitions of these metrics are provided in Appendix~
\ref{subsec:SR_BC_metrics}.

\section{Results}
\label{sec:Results}

This section first evaluates the SR models in the ``paired'' setup (Sect. \ref{subsec:paired_results}), followed by complete BC--SR chains in the ``unpaired'' setting (Sect. \ref{subsec:unpaired_results}). Finally, we assess projected fields and the preservation of climate-change signals (Sect. \ref{subsec:projections}). For limiting the scope of the study and brevity of the main text, the results from only the CFM generative hierarchy is subsequently used to present results from the ``unpaired'' setup. However, the accompanying supplementary information also contains sensitivity experiments, additional samples, evaluation of model calibration and ``unpaired'' DDIM evaluation showing similar results. 

\subsection{"Paired" super resolution on the test set (2015--2023)}
\label{subsec:paired_results}
\begin{figure}[!htbp]
    \centering
    \normalsize
    \includegraphics[width=1.00\textwidth]{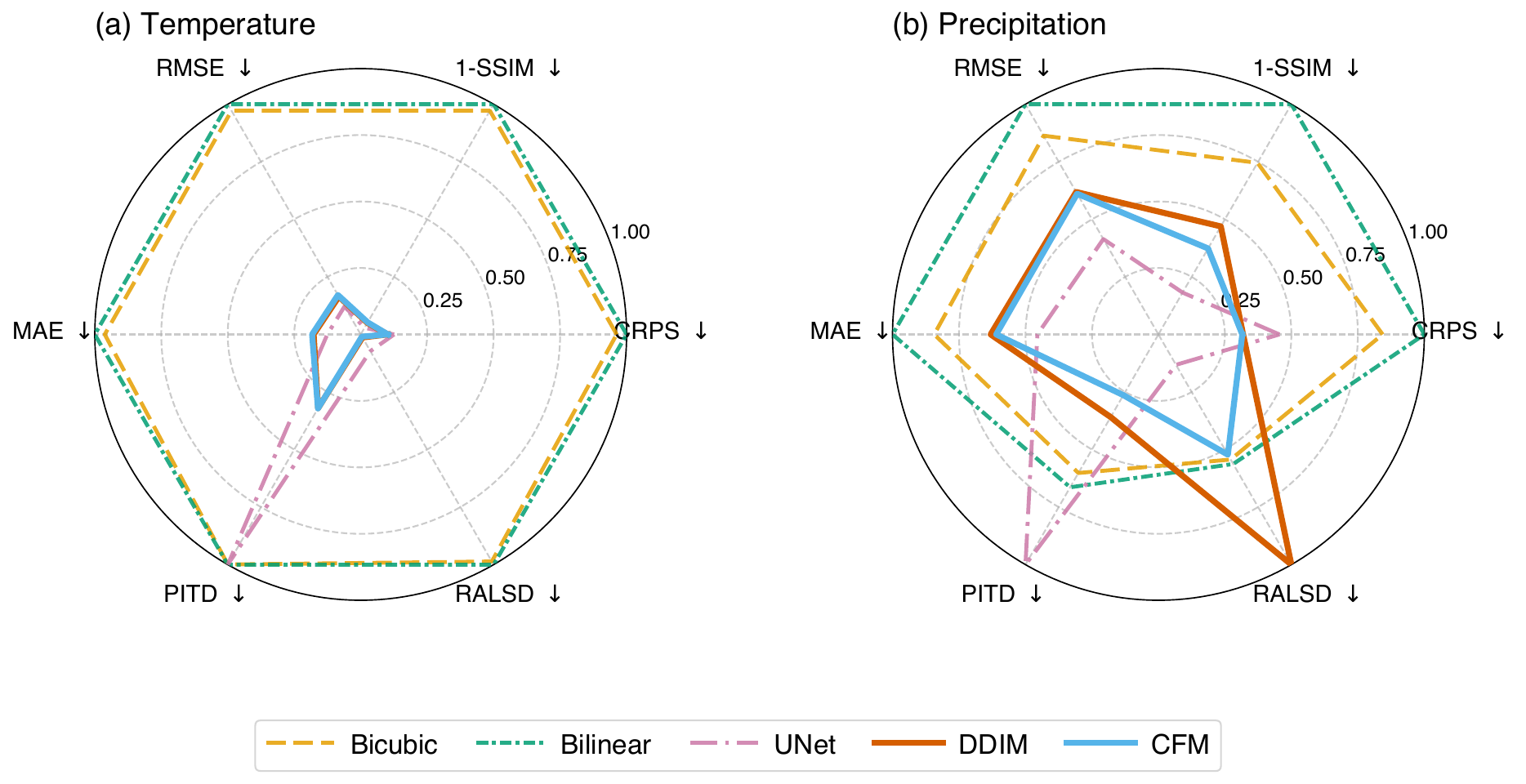}
    \caption{``Paired'' evaluation on OBS test set (2015--2023) demonstrates the added value of deterministic and generative ML for image-to-image super resolution (SR). Lower is better, with overall best model corresponding to the smallest cobweb area for both \(tas\) and \(pr\). The metrics are as follows (from extreme right, anti-clockwise) : Continuous Ranked Probability Score (CRPS); Structural Similarity Index Measure (plotted as 1-SSIM); Root Mean Squared Error (RMSE); Mean Absolute Error (MAE); Probability Integral Transform Distance (PITD); and Radially Averaged Log Spectral Distance (RALSD). All metrics have been computed per sample per timestep, followed by temporal averaging. For distributional metrics, deterministic baselines are treated as degenerate distributions. Values shown here are scaled by the metric-wise inter-model maximum for ease of visual comparison. The metrics table underlying this visualisation can be found in the appendix Table \ref{tab:Cobweb_SR_Metrics}.}
    \label{fig:Kiviat_SR}
\end{figure}

First, we assess the image reconstruction skill of ML models on daily test set frames from 2015--2023. Fig. \ref{fig:Kiviat_SR} shows a comprehensive evaluation of super resolved \textit{tas} / \textit{pr} fields across model combinations against interpolation baselines.  For \(tas\) fields, both the DDIM as well as CFM perform comparably.  All ML models demonstrate clear added value over interpolation. The generative approaches perform marginally worse than the U-Net on the image quality metrics (RMSE, MAE and SSIM). However, on distributional and spectral skill, generative approaches demonstrate added value, better capturing the underlying distribution. For (\(pr\)) fields, generative models demonstrate no added value over the deterministic U-Net on image quality metrics. However, as the CRPS of a deterministic prediction reduces to its MAE, both generative models score better than all deterministic models. Further, across scores, CFM has an edge over DDIM except for RMSE and MAE, where they both perform comparably.

\begin{figure}[!htbp]
\centering
    \noindent\makebox[\linewidth][c]{
      \includegraphics[width=1.00\linewidth]{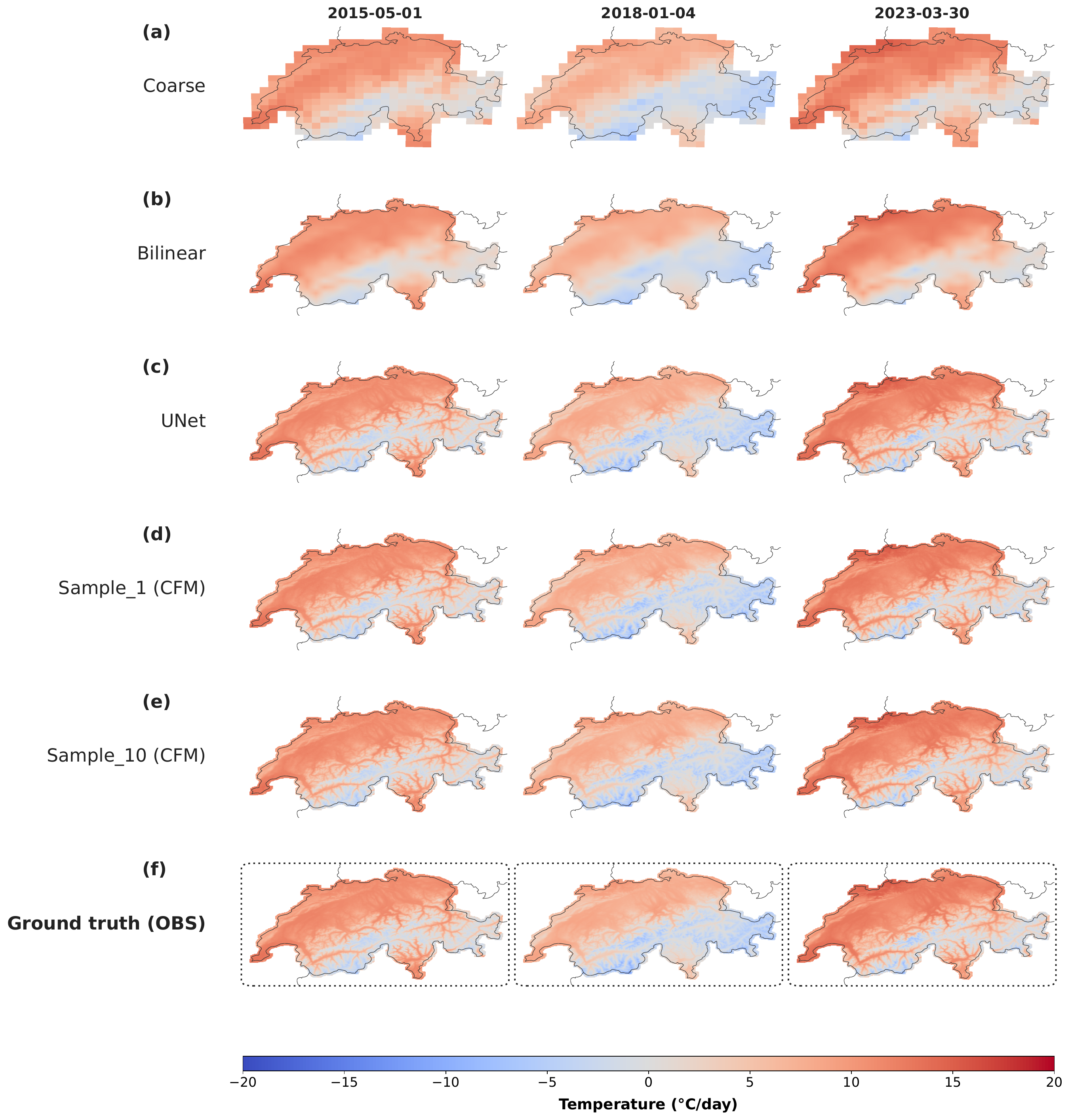}}
    \caption{CFM samples from \(tas\) in the ``paired'' setup show very good agreement with OBS ground truth frames. Sample\_1 and Sample\_10 are generated with different random seeds for the same respective timesteps.}
    \label{fig:CFM_Samples_SR_I}
\end{figure}

\begin{figure}[!htbp]
\centering
    \noindent\makebox[\linewidth][c]{%
      \includegraphics[width=1.00\linewidth]{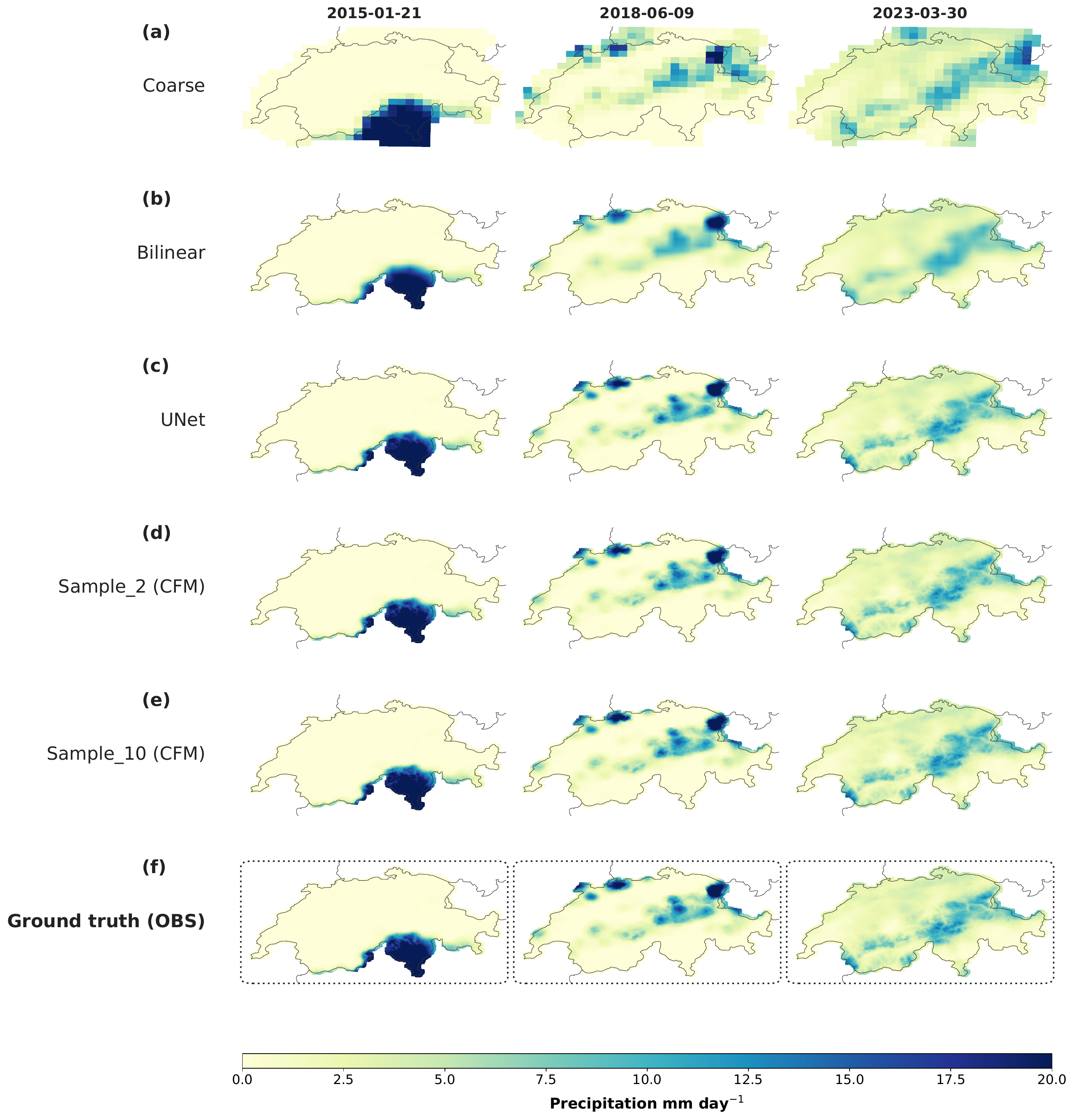}%
    }
    \caption{CFM samples from \(pr\) in the ``paired'' setup show very good agreement with OBS ground truth frames. Sample\_1 and Sample\_10 are generated with different random seeds for the same respective timesteps.}
    \label{fig:CFM_Samples_SR_II}
\end{figure}

 Upon visual inspection, it is evident from Figs. \ref{fig:CFM_Samples_SR_I} and \ref{fig:CFM_Samples_SR_II} that super resolved fields from both \(tas\) and \(pr\) exhibit better visual sharpness as compared to naive interpolation, characterised by reduced blurring and better resolved small-scale features. The corresponding frames from the residual DDIM approach for both \(tas\) and \(pr\) have also been laid down in supplementary Sec. ~S1.

\begin{figure}[!htbp]
    \centering
    \normalsize
    \makebox[\linewidth][c]{%
        \includegraphics[width=1.00\linewidth]{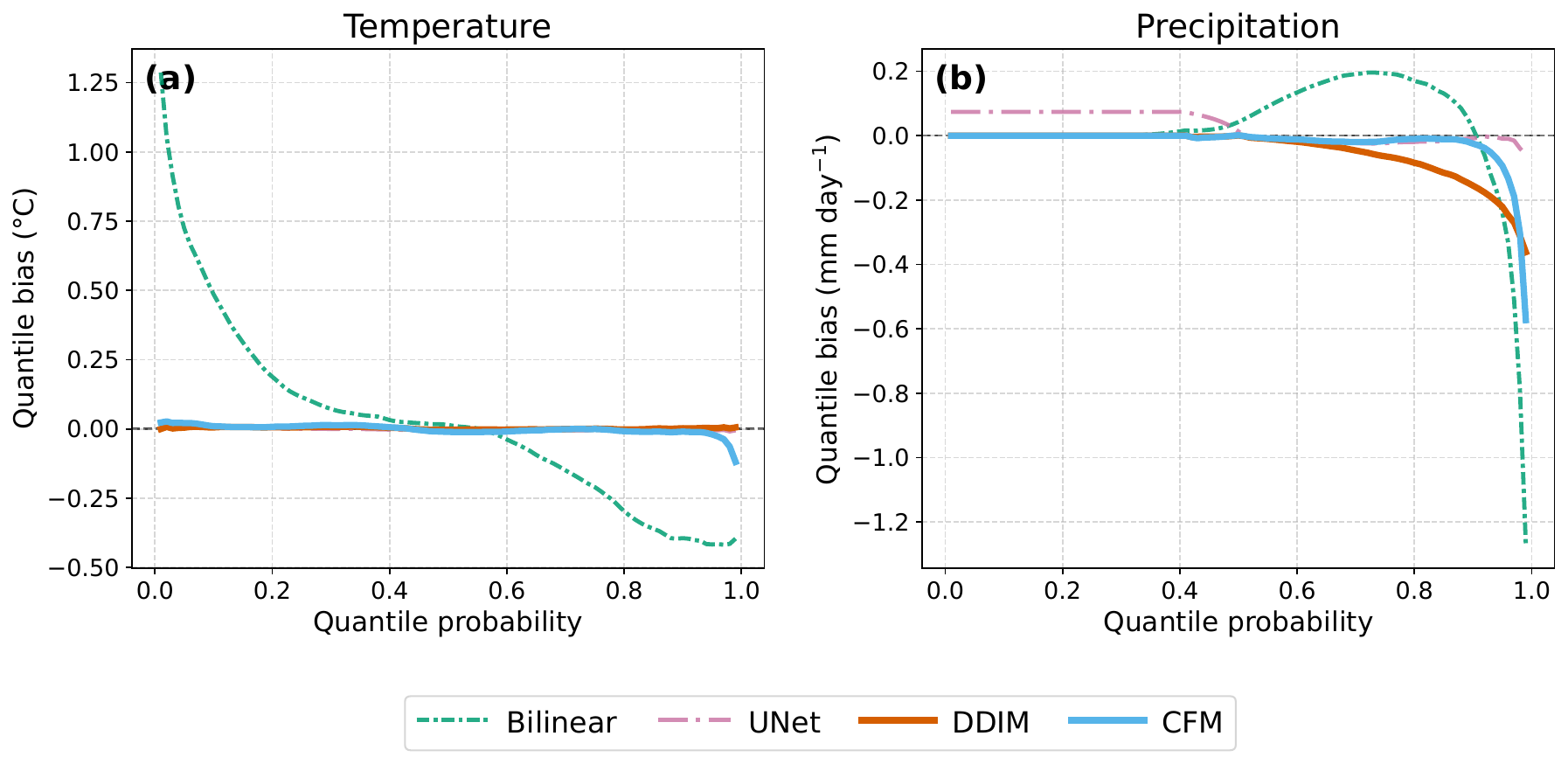}
    }
    \caption{Improvement in quantile bias and generative correction of drizzle bias of the U-Net in the "paired" setup (2015-2023) with ML models. For generative models, all members are pooled spatiotemporally. Bias is computed as the difference between the model quantile and the corresponding OBS quantile from the 0.01st to the 0.99th. Positive /negative values indicate over/underestimation.}
    \label{fig:quantile_bias_SR}
\end{figure}

Further, we inspect the bias of quantiles as in Fig. \ref{fig:quantile_bias_SR}, inferring that the \(tas\) fields benefit hugely from SR models with respect to the interpolation baseline (Panel (a)). However, there is slight over/estimation at the extreme lower/higher quantiles by the CFM model. For \(pr\) fields, while the generative models correct the drizzle bias of the U-Net, it is juxtaposed with underestimation at the highest quantiles. However, all ML models again outperform interpolation.

\begin{figure}[!ht]
    \centering
    \normalsize
    \makebox[\linewidth][c]{
        \includegraphics[width=1.00\linewidth]{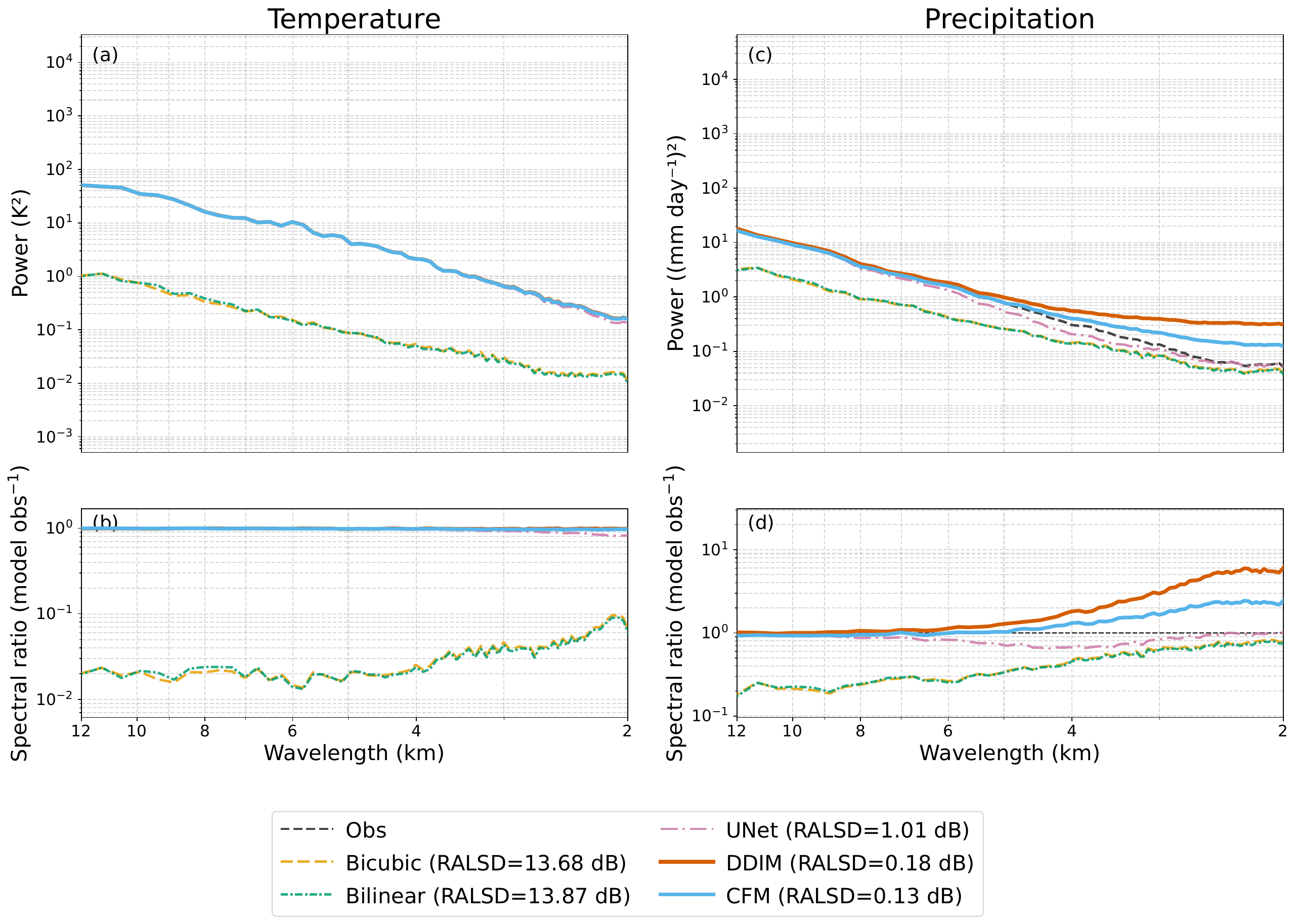}}
    \caption{Overestimation of spectral power by generative models for \(pr\) fields at sub-3km scales, potentially representative of the low effective resolution of the OBS ground truth fields. The top panels show spectral power as a function of wavelength for both fields \(tas\) and \(pr\), while the bottom panels present the corresponding spectral ratio of model to OBS to further highlight scale-specific discrepancies. The RALSD values are the same as those used scaled for Fig. \ref{fig:Kiviat_SR}.}
    \label{fig:rapsd_SR}
\end{figure}

We further plot the spectral power as a function of wavelength in km. Fig. \ref{fig:rapsd_SR} shows how accurately each model reproduces the power variability of km-scale fields, and scale-specific discrepancies (Panel (b) and (d) for each variable respectively.  For \(tas\) (Panel (a) and (b)), the deterministic U-Net as well as both generative models capture fine-scale structures more effectively than the interpolated baselines. Notably, the generative models add value at sub-3 km wavelengths as demonstrated by the power spectral ratio. Overall, the CFM achieves the lowest RALSD, corresponding to the best spectral skill among models in the "paired" setup. For precipitation (\(pr\)), it is evident that there is scope for ML models to learn conditional variance across scales. Although the CFM model achieves a marginally lower RALSD over interpolation, the conditional mean of the distribution from the U-Net is the most skilful at calibrating the variance to OBS at sub-3 km wavelengths. This could be potentially linked to the low effective resolution of the ground truth OBS \(pr\) fields, which is documented to be only of the order of $\sim$  15-20 kms as compared to its nominal resolution of $\sim$ 1 km \citep{meteoswiss2026rhiresd}. Hence, for \(pr\) fields in general for our setup, generative models tend to overestimate variance. However, the validation of this high-frequency noise at sub-3 km scales, due to the target OBS used in this study, is considered outside scope.

Overall, these findings suggest that the full-field CFM is sufficiently skilful overall (as measured across the majority of metrics across the two downscaled variables)  to super-resolve bias-corrected model outputs in our "unpaired" setup and present the results in the main text. However, the results from the DDIM downscaled fields is also provided in the supplementary information.

\subsection{"Unpaired" evaluation of ALP-FINEv1.0 on the overlapping test set (2015-2023)}
\label{subsec:unpaired_results}

Standard computer vision  metrics are insufficient for assessing performance on climate timescales \citep{rampal2026cordex}. Note that for reasons of computational feasibility and for investigating the added value of image-to-image super resolution, the time conditioning in the "unpaired" setup been assumed to have been inherited from the bias corrected RCM outputs. The stochastic samples are generated independently per each timestep by the generative models. Although all realisations are conditioned on the same large-scale forcing, the stochastic component introduced by the diffusion process does not guarantee temporal consistency between consecutive samples.  Hence, we instead use distributional metrics to provide a holistic picture of mean bias, pixel-wise intervariable and temporal coherence as well as spatial dependence.  A brief description of the metrics used in this section can be found in appendix Sec. \ref{subsec:SR_BC_metrics}. 

\begin{figure}[!htbp]
    \centering
    \normalsize
    \noindent\makebox[\linewidth][c]{
      \includegraphics[width=1.05\linewidth]{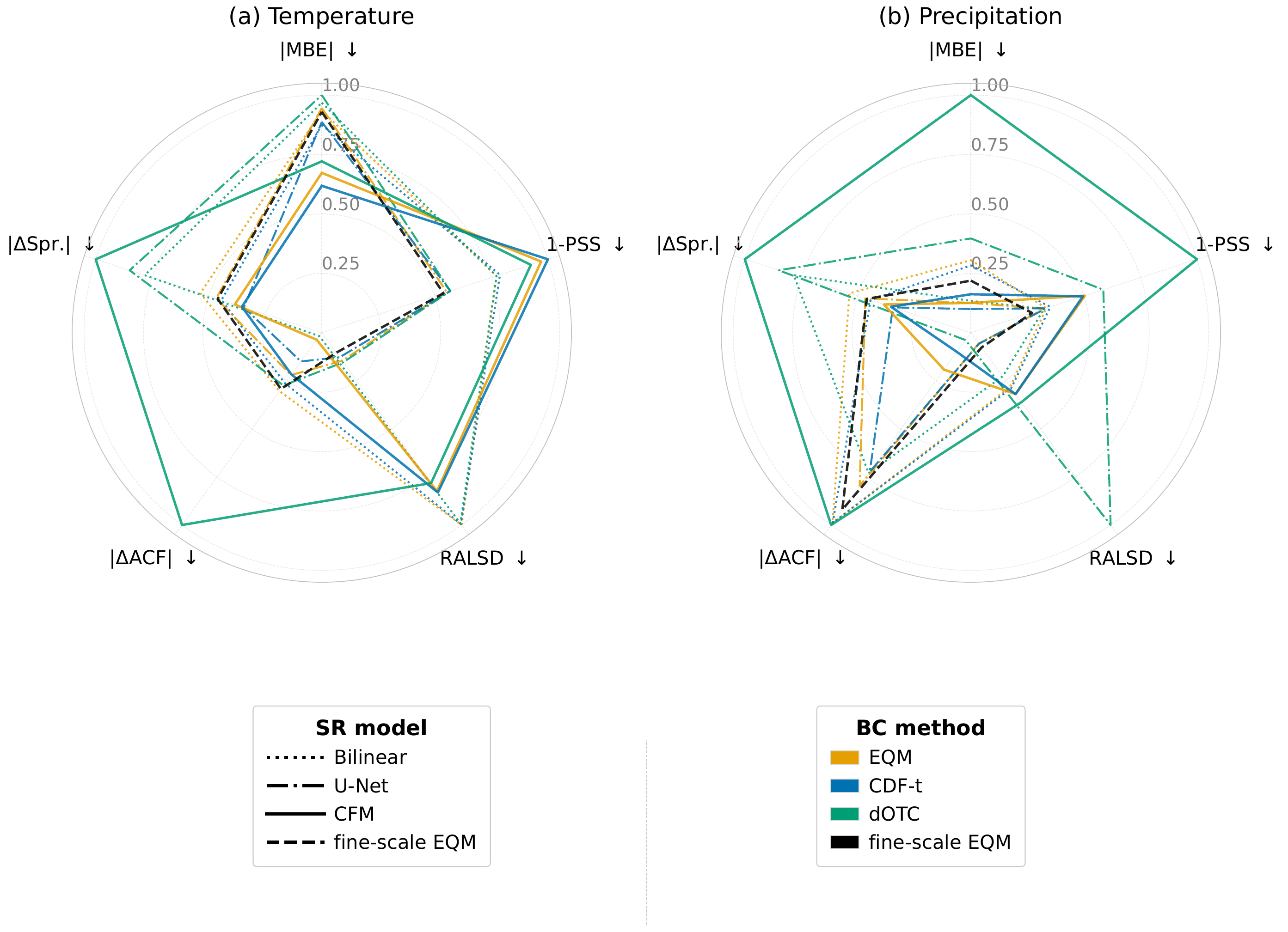}}
      
    \caption{"Unpaired" evaluation on the overlapping test set (2015-2023) illustrating improvements in mean bias, temporal coherence as well as intervariable consistency over the ``fine-scale EQM'' baseline. Colours correspond to the respective BC method, while line styles denote the corresponding SR model . All comparisons have been made at the target resolution of 1 km. Metrics used are as follows (from the top, clockwise): Ensemble Mean Bias Error (MBE); Perkins Skill Score (plotted as 1-PSS); Time averaged Radially Averaged Log Spectral Distance (RALSD); $\Delta$ 1d Autocorrelation Function (ACF) and $\Delta$ Spearman correlation coefficient. As Spearman correlation coefficient is a measure of pixel-wise temporal intervariable dependence, it is plotted on both plots. All metrics except RALSD have been calculated with ensemble means.}
    \label{fig:Kiviat_BCSR}
\end{figure}

Fig. \ref{fig:Kiviat_BCSR} shows five metrics for \(tas\) and \(pr\) fields. For \(tas\), we find improvements in mean bias, temporal coherence as well as intervariable consistency over the ``fine-scale EQM'' baseline. Mean Bias Error calculated with the ensemble mean (MBE) shows improvements for all cases, suggesting that even when coarse model outputs are bias-corrected at their native resolution (and not at $\sim$ 1 km), ML models skilfully adjust errors at km scales. Deterministic U-Net is comparable to ``fine-scale EQM'' for Perkins Skill Score (PSS), indicating overall distributional fidelity is preserved by the conditional mean as predicted by the U-Net regressor across BC methods, if not improved. However, all ML models distort the overall distribution, which is highly sensitive to bin widths. The spectral skill for time-averaged spectra is comparable between ``fine-scale EQM'' and deterministic U-Net when used with univariate BC methods for this setup. All models perform better over ``fine-scale EQM'' for temporal consistency as quantified by the 1d Autocorrelation Function (ACF) with the mean of the generative ensembles. All models preserve intervariable consistency in time except the dOTC and its ML resolved counterpart, indicating that ML models trained in multichannel format perform better for preserving intervariable and temporal relationships, even when the BC method is univariate. Notably for \(pr\) fields, ``fine-scale EQM'' is demonstrated as being an extremely strong baseline for this chosen set of metrics, demonstrated by both distributional as well as spectral skill. This could also again be potentially due to the low effective resolution of the OBS ground truth, which makes regression to the mean appear skilful over generative models. The ensemble mean fields from CFM model again exhibit improved temporal coherence as shown by $\Delta$ 1d ACF cross BC methods regardless of the choice of BC method, improving EQM as well as CDF-t by a substantial margin. The corresponding Kiviat plot for DDIM models show similar patterns and has been provided in appendix Sec. ~S5 of supplementary information.

\begin{figure}[!ht]
\centering
\normalsize
{%
\includegraphics[width=0.85\textwidth]{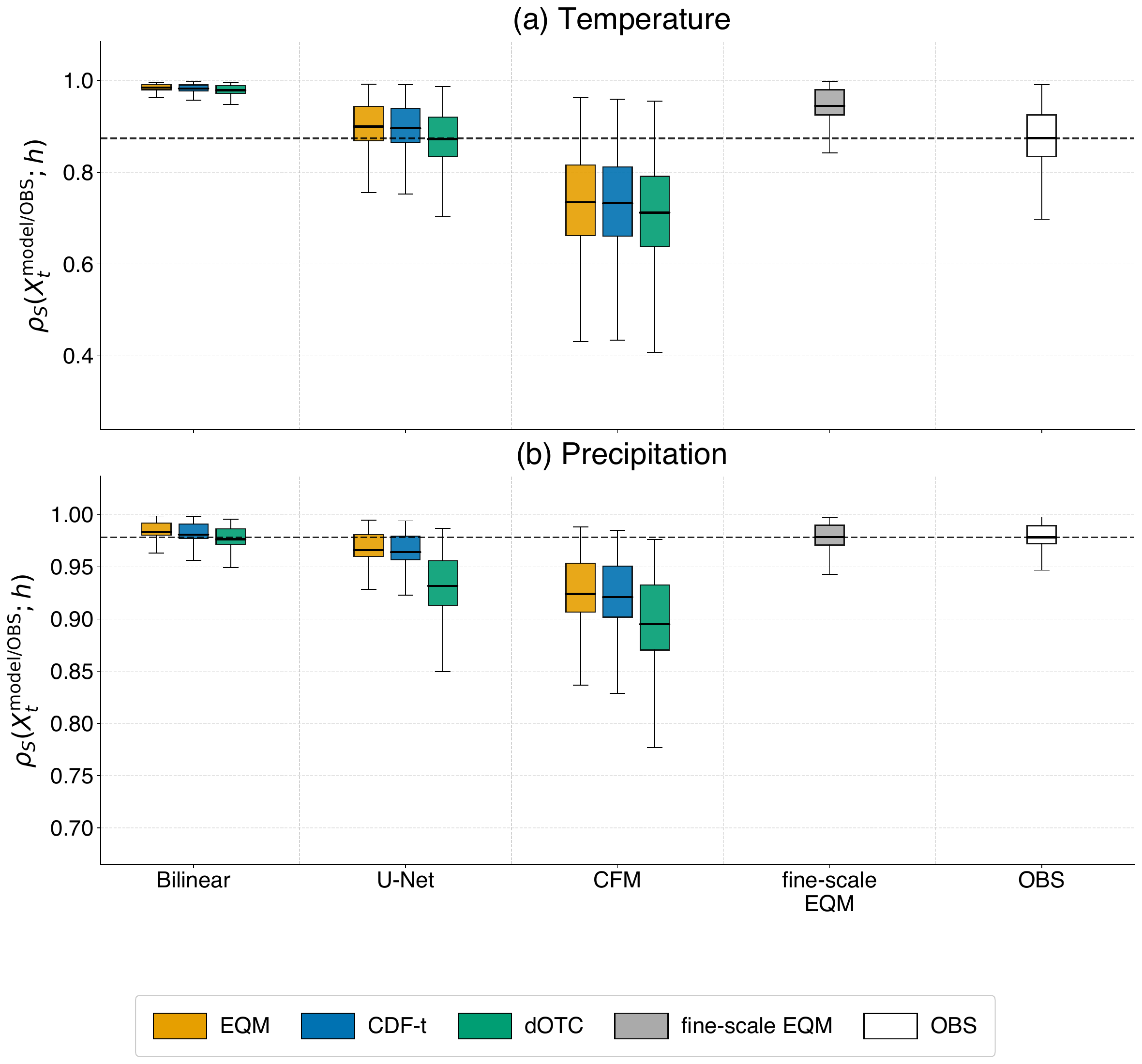}
    }
    \caption{Underestimation of spatial autocorrelation by generative models illustrated by the distribution of frame-wise spatial rank autocorrelation coefficients for daily temperature and precipitation fields for the 1-4 kms bin. The reference line denotes the mean of the OBS distribution of correlation coefficients}
    \label{fig:spatial_autocorr}
\end{figure}

To complement the pixel-wise metrics in the ``unpaired setup'',  we attempt an "unpaired" evaluation of spatial univariate as well as intervariable dependence. This is because the added value of SR methods is expected to be in space rather than time. Note than for this section, a wet day threshold of 1 mm/day is applied to all \(pr\) fields. We calculate two kinds of spatial metrics in this section, one for spatial univariate consistency and another for intervariable dependence in space rather than in time. 

Firstly, we calculate spatial rank correlation coefficients for different model combinations for lag $h$ for comparison with OBS ground truth, and pool them to look at the distributions of spatial autocorrelation coefficients, $\rho_S(X_t^{\mathrm{model/OBS}}; h)$. This is used to evaluate overall spatial dependence structure, as no strict pairwise correspondence can be analysed using an error metric in this setup otherwise. For a description of the metric, refer to appendix Sec. \ref{subsubsec:spatial_autocorr}. Fig. \ref{fig:spatial_autocorr} shows distributional bar plots of spatial coefficients for lags 1-4 km. For \(tas\) fields, while both bilinear as well as ``fine-scale EQM'' are overestimating univariate spatial consistency,  deterministic U-Net in all cases calibrates model runs to ground truth more skilfully. However, generative ensemble across BC methods suffer from spatial negative over-correlation. For \(pr\) fields for these lags, while U-Net and fine-scale EQM perform comparably, the same underestimation pattern persists. The corresponding analysis with the DDIM ensemble shows similar pattern, and has also been provided for reference in the Sec. ~S5 of supplementary information.

\begin{figure}[!htbp]
\centering
\normalsize
    \noindent\makebox[\linewidth][c]{
      \includegraphics[width=0.90\linewidth]{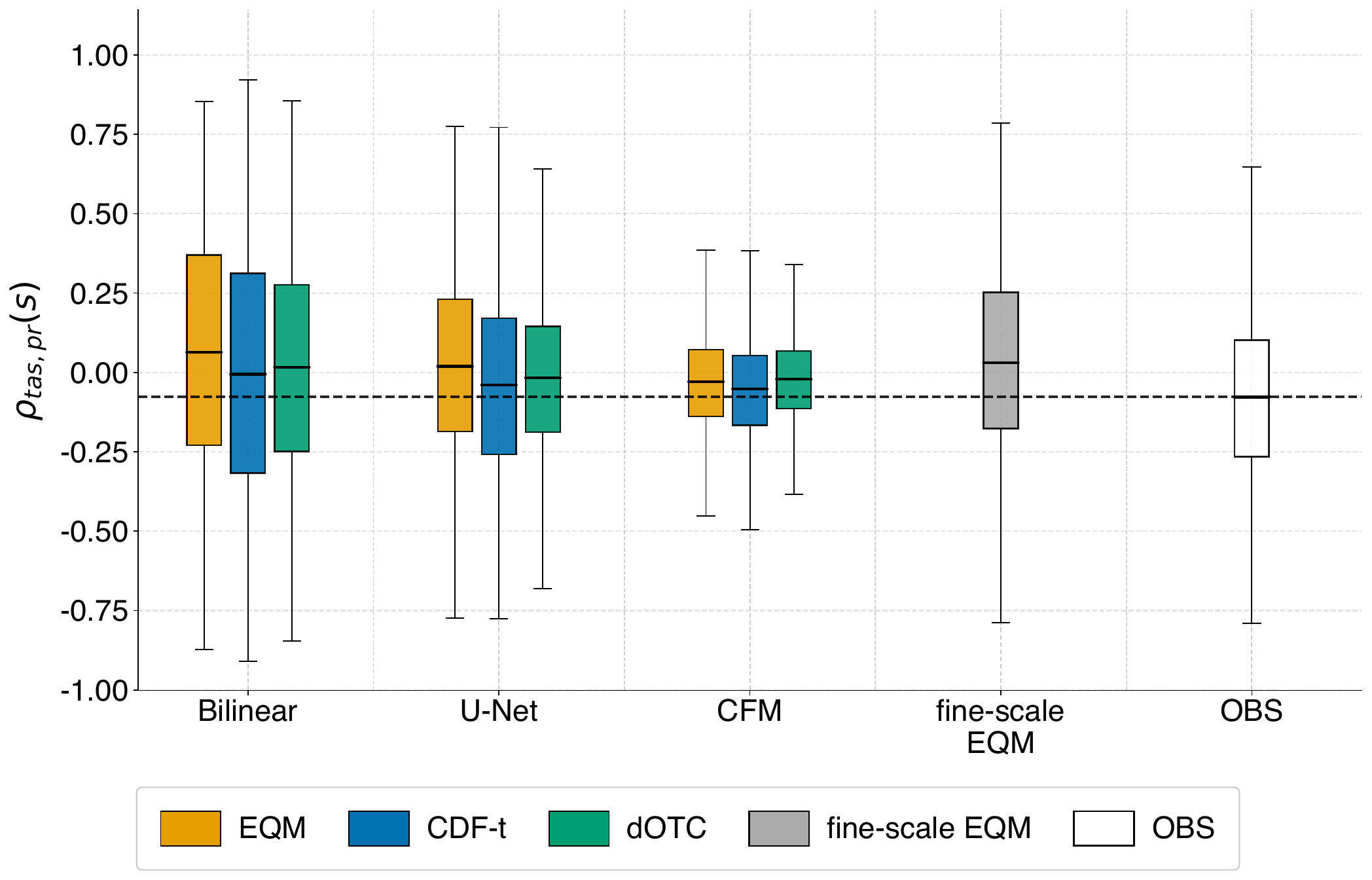}}
    \caption{Narrow spread of the generative models in the distribution of spatial intervariable rank correlation coefficients $\rho_{tas,pr}(s)$ from generative ML models between daily temperature and precipitation, compared to OBS (extreme right) as well as ``fine-scale EQM'' (penultimate, from extreme right).}
    \label{fig:intervariable_spatial}
\end{figure}

Secondly, we assess the spatial intervariable dependence between \(tas\) \(pr\) fields by calculating the rank spatial correlation coefficient $\rho_{tas,pr}(s)$ for OBS, ``fine-scale EQM'' as well as all model combinations. Coefficients are calculated for each timestep and for each sample separately (for metric description, refer appendix Sec. \ref{subsubsec:spatial_intervariable_spearman}. Fig. \ref{fig:intervariable_spatial} presents the results. We find that the deterministic U-Net models serve to calibrate the distribution of coefficients with respect to OBS. However, the generative models have a narrower distributional spread with respect to OBS in the generative ensemble, indicating underdispersion. The corresponding similar plot for DDIM has also been included in appendix Sec. ~S6 of supplementary information.

\subsection{Post-test period projection fields and trend preservation}
\label{subsec:projections}

For post-test projection period (2024-2099) where no ground truth OBS are available, we first a visual inspection of the fields, and conclude with an assessment of how SR models affect bias corrected fields with regards to trend preservation of the coarse RegCM5.0 ensemble.

\begin{figure}[!htbp]
    \centering
    \includegraphics[width=0.75\textwidth]{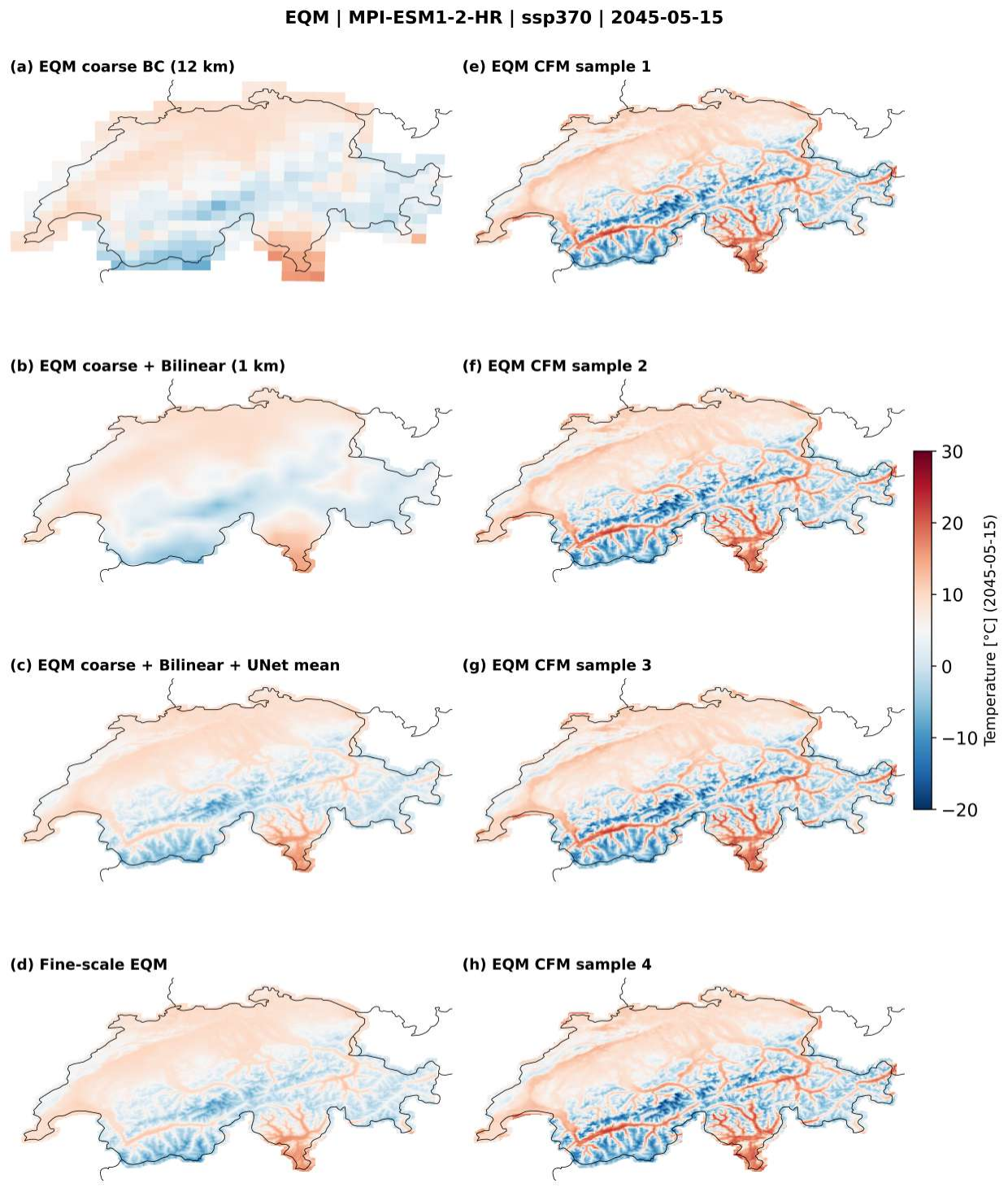}
    \caption{Downscaled frames with the CFM model for Empirical Quantile Mapping (EQM) BC method, for a single model chain (MPI-ESM-HR), for a single illustrative timestep (2015-05-15) for \(tas\) from ALP-FINEv1.0, along with the ``fine-scale EQM'' baseline (panel (d)).}
    \label{fig:samples_alpfine_main_1}
\end{figure}

\begin{figure}[!htbp]
    \centering
    \includegraphics[width=0.75\textwidth]{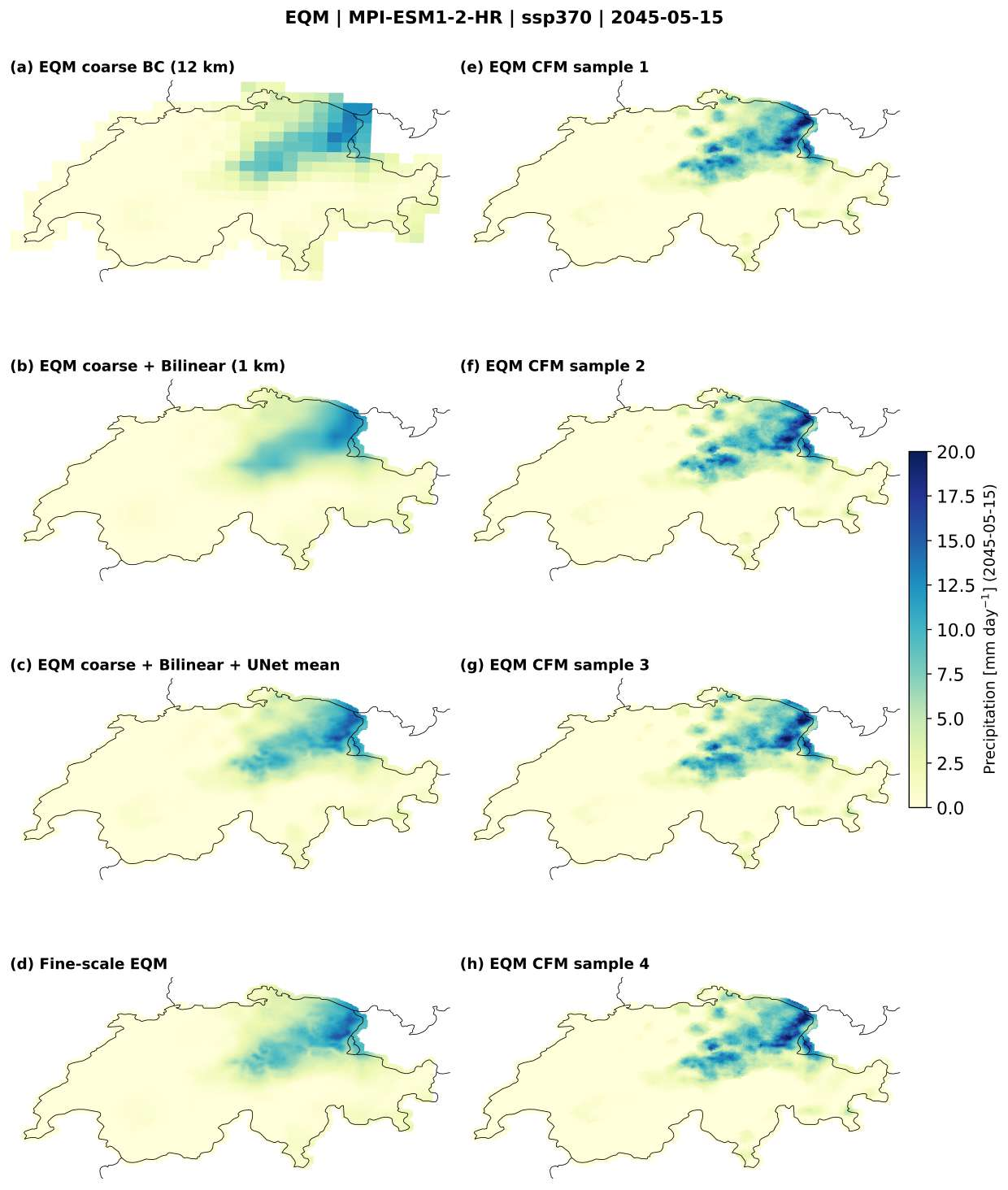}
    \caption{Downscaled frames for a single illustrative timestep for Empirical Quantile Mapping (EQM) BC method , for a single model chain ( MPI-ESM-HR), for a single illustrative timestep (2045-05-15) , for \(pr\) from  ALP-FINEv1.0, along with the fine-scale EQM baseline (panel (d)).}
    \label{fig:samples_alpfine_main_2}
\end{figure}

Figs. \ref{fig:samples_alpfine_main_1} and \ref{fig:samples_alpfine_main_2} provide two example frames from two model chains of ALP-FINEv1.0 temperature and precipitation fields, compared against the bias-corrected and interpolated baselines as well as the fine-scale EQM. The samples indicate visual sharpness over non ML baselines. However, validation of those fields is not possible given the constraints. Additional examples of downscaled frames using super resolution in conjunction with CDF-t and dOTC BC methods using both CFM as well as DDIM can be found Sec. ~S6 in the supplementary information.

\begin{figure}[!htbp]
    \centering
    \includegraphics[width=1.00\textwidth]{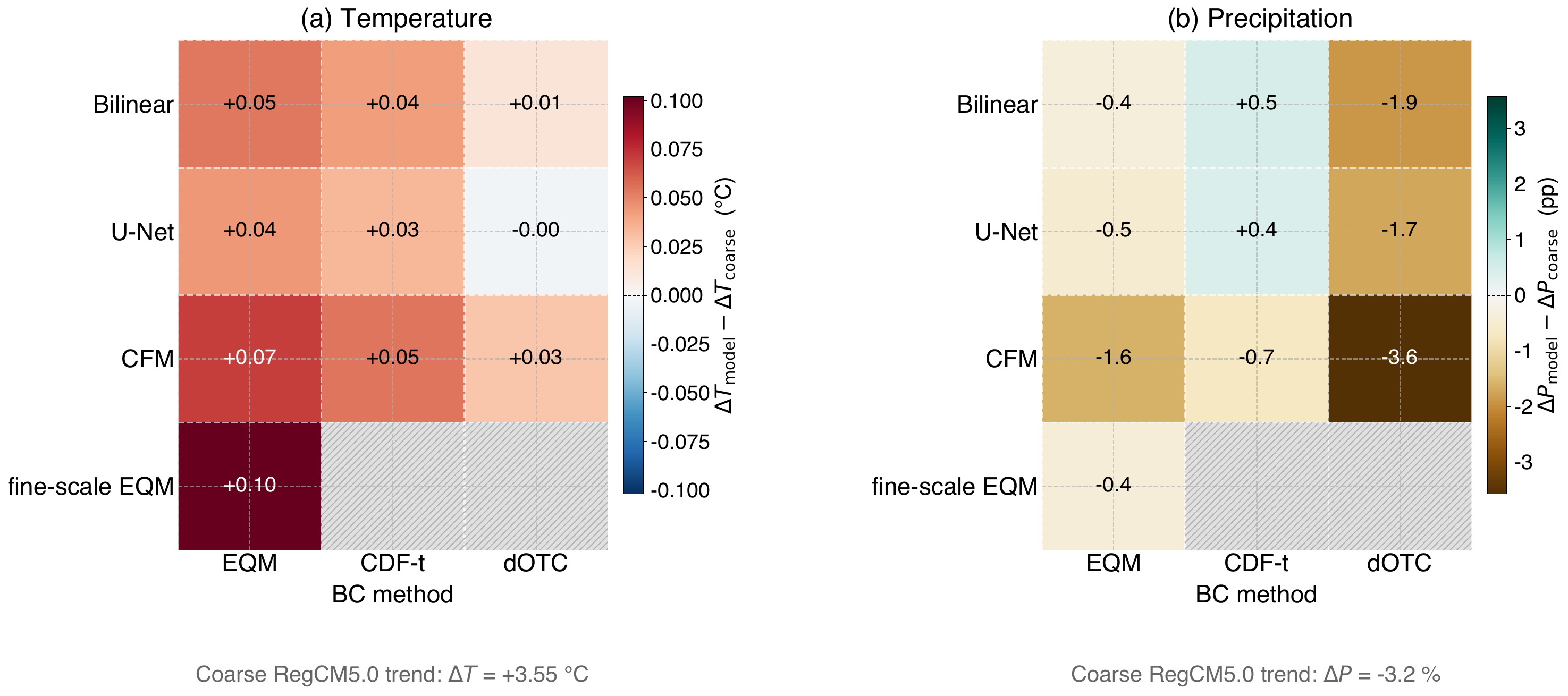}
    \caption{Trend preservation shown to be dominated by the choice of the BC method. All trends have been calculated as either absolute change (for \(tas\)) or relative change (for \(pr\), \%) of spatio-temporal means of 2070-2099 over 1981-2010 (see appendix Eq. \ref{eq:trend}). Cells in the heat map show deviation in percentage points for \(pr\) and absolute change over the trend for RegCM5.0 \(tas\).}
    \label{fig:trend_CFM}
\end{figure}

Lastly, we look at how the ALP-FINEv1.0 framework affects trend preservation, assuming the coarse RegCM5.0 model trends are themselves correct. For this purpose, we use  the temporal mean climatology of 2070–2099 (scenario) over 1981-2010 (historical period) to calculate the trends for our setup. The temperature trends are reported as absolute change, while  \% change is reported for precipitation (refer appendix Sec. ~\ref{subsubsec:trend}). Fig. ~\ref{fig:trend_CFM} presents the results for CFM hierarchy of models in conjunction with the three BC methods. For \(tas\), there is no overestimation or underestimation of trends with respect to the RegCM5.0 ensemble (coarse RCM runs) with our setup. On the other hand, fine-scale EQM slightly overestimates trends. A mixed picture emerges for \(pr\), with dOTC exhibiting a considerably large drying trend exacerbated by the corresponding ML model. CDF-t (and its corresponding SR models), perform best at preserving the coarse RCM trend for precipitation with slight underestimation of the dry trend. Overall, all SR models exacerbate the trends already exhibited by corresponding BC method. Overall, these results seem to be dominated by the choice of the BC method rather than super resolution model. The corresponding plot for DDIM models is in appendix Sec. ~S7 from the supplementary information.

\section{Discussion}
\label{sec:discussion}
The results of Sect.~\ref{sec:Results} indicate that ``paired'' benchmarks alone are an unreliable guide for downscaling applications on climate timescales, and that BC--SR chains complement ``fine-scale EQM'' mainly in removing biases and improving spatial structure. To interpret these findings, we anchor this section around four major themes : 1) discussing why the relative performance of the SR models changes between the ``paired'' and ``unpaired'' setups (Sect.~\ref{subsec:disc_paired}); 2) how the effective resolution of observationally derived gridded products (such as OBS in this particular case) may limit the added value of SR (Sect.~\ref{subsec:disc_effres}); 3) where BC--SR chains add value over ``fine-scale EQM'' (Sect.~\ref{subsec:disc_fineEQM}), and lastly; 4) how they modify the change signal simulated by the RCM (Sect.~\ref{subsec:disc_change}), before turning to the limitations of this study (Sect.~\ref{subsec:disc_limitations}).

\subsection{``Paired'' benchmarks are an incomplete test for downscaling of climate projections}
\label{subsec:disc_paired}
The relative performance in the ``paired'' setup does not carry over to the ``unpaired'' setup, because each SR model responds differently to the inputs produced by univariate/multivariate BC method. In both univariate cases, the U-Net yields the \(pr\) spectra closest to the OBS reference, closer even than those of ``fine-scale EQM'', which is nonetheless an extremely potent methodological baseline in this setup and with this OBS ground truth dataset. After dOTC, however, the \(pr\)  spectra degrades sharply. This sensitivity of SR to its inputs is consistent with \citet{reddy2025limitation}, who found that SR models trained on coarsened high-resolution fields underestimate magnitudes and introduce spatial inconsistencies when applied to actual coarse model outputs. We expect this mismatch to be the largest for coupled GCM-driven simulations (as is our case), whose large-scale states are both biased and asynchronous with ground truth  OBS, and smaller for reanalysis-driven RCM simulations and atmosphere-only simulations forced by observed SSTs, whose forcing keeps their state of internal variability closer to OBS.

In context of the literature broadly, our design choices serve to complement recent ML downscaling studies. GenFocal \citep{wan2026regional} chains a learned coarse de-biasing with diffusion-based SR towards ERA5 at 0.25$^\circ$, and compares it with the same diffusion-based SR applied without de-biasing or after quantile mapping; however, it does not vary the SR model type itself. Contrastingly, ALP-FINEv1.0 feeds every BC method into both deterministic and generative SR models (using both residual and full-field approaches respectively), uses km-scale observationally-derived OBS as target, and compares the resulting BC--SR chains with the operational ``fine-scale EQM''. Although the \(pr\)  OBS fields are effectively coarse (Sect.~\ref{subsec:disc_effres} and \citep{meteoswiss2026rhiresd}), the framework can be applied practically unchanged to observations/derived products with a higher effective resolution in different regions as they become available.

Hence, SR models intended for climate projections should also be benchmarked in the ``unpaired'' setup, with several BC methods as inputs, because their robustness to the input distribution can matter as much as their ``paired'' skill on limited test sets. How deterministic and generative SR models extrapolate beyond their training distribution remains an open question in applied ML \citep{kamb2025analytic}, and most generative models that perform well in present climate underestimate the change in precipitation extremes \citep{ward2025intercomparison}. Continued research on SR extrapolation is therefore needed for concrete climate applications, beyond the pseudo global warming experiments currently used to test the generalisability of deterministic ML models \citep[e.g.][]{hernanz2024limitations}.

\subsection{The effective resolution of observationally-derived ground truth products may limit the added value of SR}
\label{subsec:disc_effres}

The choice of the BC method largely determines the distributional skill for precipitation, which may partly reflect that the OBS constrain the relationship learned by SR only down to their effective resolution of the dataset itself. For the precipitation analysis RhiresD, the effective resolution is of the order of 15--20\,km, likely even coarser in high mountains and outside Switzerland, and recommends interpreting its estimates as area means over a 250--400\,km$^2$ surrounding, without expecting them to represent statistics on local precipitation extremes \citep{meteoswiss2026rhiresd}.  Precipitation--topography relationships, estimated by local weighted linear regression, enter only the interpolation of a monthly 1971--1990 climatology \citep{daly1994statistical,daly2002knowledge}, whereas daily relative anomalies are interpolated with a modified SYMAP scheme \citep{shepard1984computer}, emphasising measurements close to the analysis point or directionally isolated around it \citep{frei1998precipitation,frei2006future,meteoswiss2026rhiresd}. Hence, \(pr\) fields in OBS are much smoother than real \(pr\) fields at the nominal km scale \citep{meteoswiss2026rhiresd}, and day-to-day, non-linear variations of \(pr\) with elevation \citep{benoit2024precipitation} are not represented below the station spacing. In contrast, the OBS \(tas\) analysis (TabsD) uses daily non-linear vertical profiles and non-Euclidean distances \citep{frei2014interpolation}. It follows that the SR model improves distributional skill for \(tas\).

This limit also constrains what our evaluation can reliably verify for the present setup. In the ``paired setup'', the generative models add precipitation variance at wavelengths below about 4\,km; because RALSD measures departures from the OBS spectrum, this variance counts as an error, although the ground truth cannot confirm whether it is realistic. These limits favour model parsimony. Analysis of cross-sectoral simulations from the Inter-Sectoral Impact Model Intercomparison Project (ISIMIP; \citealp{frieler2017isimip2}), \citet{malle2025and} found that impact model skill improve the most when resolution increases from 60 to 10\,km, whereas further refinement to 3 and 1\,km yields more modest and inconsistent benefits. Higher resolution helps temperature-sensitive models and topographically complex regions most, whereas precipitation-driven systems show weaker and less systematic improvements. Given that the U-Net infers about 2000 times faster than the generative models (Table~\ref{tab:Compute}), km-scale generative SR of precipitation is not yet justified provided effective resolution of OBS improves.

\subsection{Fine-scale EQM is an extremely strong baseline for the ``unpaired'' setup, whereas deterministic BC--SR chains add value through spatially coherent fields}
\label{subsec:disc_fineEQM}

Another noteworthy result is that while ``fine-scale EQM'' remains the most skilful on pixel-wise metrics, whereas BC--SR chains do add value in the overall spatial structure. Fine-scale EQM yields the best PSS (the lowest 1-PSS) for both variables and the best temperature spectra. As for spatial structure,  the interpolated coarse RCM outputs overestimate and have a very narrow spread autocorrelation coefficients. The U-Net is able to correct the the overall distribution of these coefficients better than the ``fine-scale EQM''. However, the spatial structure is  slightly is again negatively overestimated with all BC methods by the generative models at 1--4\,km, indicating under-dispersive nature of generative models applied to bias corrected chains. After univariate BC, the U-Net also yields precipitation spectra marginally closer to OBS than ``fine-scale EQM'', and a spatial temperature--precipitation dependence modestly closer to the target. Evaluations relying only on local metrics would naturally favour fine-scale EQM, consistent with its calibration on each 1-km pixel. Local distributions are partly matched by construction: \citet{chandel2024state} showed that even random fields, once bias-corrected, reproduce the observed mean precipitation pattern and seasonal cycle about as well as bias-corrected GCMs. Downscaling evaluation should therefore include spatial metrics whenever the target application depends on the coherence of spatial structure.

For generative models, the ensemble mean and the individual members are best evaluated separately. The ensemble mean reduces the temperature bias, but the members underestimate spatial autocorrelation and spatial temperature--precipitation dependence, with a spread of daily coefficients about half the observed one. Both deficits are consistent with small-scale variability added independently to each variable. Temporal metrics, however, can here only be computed on the ensemble mean, because daily samples are drawn independently and members therefore cannot be followed in time; this known limitation of spatial SR motivates spatio-temporal SR \citep{defez2026spatiotemporalSR}.

\subsection{The change signal depends mainly on BC}
\label{subsec:disc_change}

We assume that the change signal simulated by the RCM (in this case RegCM5.0) is credible and that any modification by the BC--SR chains requires a physical justification \citep[][Sect.~12.9]{maraun2018statistical}. For \(tas\), all methods, including ``fine-scale EQM'', stay within about 0.1\,$^\circ$C of the simulated warming of 3.55\,$^\circ$C. For \(pr\), the univariate BC methods and ``fine-scale EQM'' stay within 0.5 percentage points of the simulated decrease of 3.2\,\%, whereas dOTC amplifies the decrease by 1.9 percentage points. The U-Net preserves the change produced by each BC method to within 0.2 percentage points, whereas the CFM amplifies the decrease by a further 1.1--1.9 percentage points, comparable to the modification by dOTC (0.1--0.8 percentage points for the DDIM). Whereas ML downscaling can underestimate future change \citep{doury2023regional,gonzalez2025deep,ward2025intercomparison,rampal2026cordex}, although not systematically \citep{legasa2023assessing}, our generative models thus serve to amplify the simulated decrease in domain-mean \(pr\). These results motivate extending trend preservation to the entire BC--SR chain and evaluating changes in extremes and spatial patterns to better distinguish the effect of BC methods, noting that domain-mean precipitation changes already discriminate between them.

\subsection{Limitations}
\label{subsec:disc_limitations}
This study has a set of limitations worth mentioning in the current setup. Firstly, the evaluation period spans only 9 years, so that internal variability affects the ``unpaired'' metrics (Sect.~\ref{subsec:splits}) due to effect of natural climate variability. Secondly, the evaluation also covers one RCM driven by three GCMs, one scenario and one region, and evaluates change signals as domain means. This is for computational feasibility and meant to be presented as a proof-of-concept rather than a product. Thirdly, the BC transfer functions are not cross-validated, to keep an independent evaluation period approaching a decadal timescale. Fourthly, BC is applied pixel-wise rather than to entire fields \citep{franccois2020multivariate}, for three reasons: computational feasibility, need for establishing comparability with ``fine-scale EQM'', and because 30 years of daily data poorly constrains high-dimensional joint distributions. Further, there is a considerable influence of design choices. For instance, reversing the order of BC and SR \citep{wang2024multivariate} is out of scope because it would likely make the SR component depend on the GCM--RCM chain and the BC component more expensive. Additionally, SR is trained on coarsened OBS dataset only, with topography as the only static predictor, and multichannel (joint) training on both variables may calibrate fine-scale noise poorly when their distributions differ. Finally, decomposing uncertainty between scenario, model, internal variability and downscaling method \citep{hawkins2009potential,giorgi2010uncertainties,rajczak2017projections,visser2000identifying,zhang2024new} is also outside scope, as it would require many more GCM--RCM combinations.

\section{Conclusion}
\label{sec:conclusion}

Through ALP-FINEv1.0, we separate BC from SR to test whether ``paired'' benchmarks are a reliable guide for climate applications, and for which properties BC--SR chains can complement ``fine-scale EQM'' for observational downscaling, the methodological baseline for Swiss Climate Change Scenarios \citep{MeteoSwissETHZurich2025}. To this end, it chains 3 coarse BC methods with 3 observationally-trained SR models to downscale daily temperature and precipitation from 3 CMIP6-driven RegCM5.0 simulations to 1\,km over Switzerland, and evaluates the resulting BC--SR chains over the independent 2015--2023 test set in the ``paired'' and ``unpaired'' setups.

Four findings stand out. First, in the ``paired'' setup with image-to-image super resolution (SR), all models outperform interpolation on pixel-wise errors and probabilistic scores. Notably, both generative models (DDIM and CFM) perform the most skilfully on probabilistic scores but produce more small-scale precipitation spectral variability than the target; the two generative models perform similarly for temperature, whereas flow matching (CFM) yields better-calibrated precipitation ensembles than residual diffusion (DDIM). Second, in the ``unpaired'' setup, the relative performance of the SR models are dominated by the corresponding BC method, as the BC method largely determines the distributional skill for precipitation, and univariate BC methods provide the most robust SR inputs. Third, no configuration is best on every property: ``fine-scale EQM'' leads on pixel-wise metrics, whereas BC--SR chains add value in spatial structure by calibrating the mean, however, being underdispersive in the generative case. Fourth, all BC--SR chains stay within about 0.1\,$^\circ$C of the warming simulated by the RCM, whereas the precipitation change depends mainly on the BC method and is generally amplified by the generative models.

These findings point to four potential avenues and priorities for future investigation. First, observationally-derived products with improved km-scale effective resolution and long records are needed to verify what SR adds for precipitation. Radar--rain-gauge analyses such as CombiPrecip, available hourly at about 1\,km since 2005 \citep{sideris2014real,meteoswiss_combiprecip}, resolve smaller scales but cover too short a period for climatological applications. This warrants a need for combining them with gauge-based analyses and methods that relate station data to topography beyond linear relationships. Probabilistic analyses such as RhydchprobD, a 50-member ensemble of area-mean daily precipitation \citep{frei2019ensemble,meteoswiss2019rhydchprobd}, could help quantify observational uncertainty in the evaluation and, provided that its ensemble members are available on the native grid, provide more appropriate training data for generative models, whether they are trained for BC, SR, or both. Second, evaluations of SR in the ``unpaired'' setup need metrics that go beyond pixel-wise evaluation and include spatial and intervariable properties, reported for individual ensemble members as well as means. Third, BC of entire fields could be learned rather than applied pixel-wise, but such supervised learning requires ensemble simulations that have time correspondence with observations. For instance,  DySCo obtains such pairs by nudging a data-driven emulator of the GCM towards coarsened reanalysis \citep{stamatelopoulos2026dysco}, building on nudging-based debiasing \citep{barthelsorensen2024nonintrusive}. Fourth, the robustness of deterministic and generative SR models to distribution shifts, such as warming or bias-corrected inputs, should be tested further over longer periods: in perfect-model frameworks and emulation setups with large ensembles at varying resolutions \citep{rampal2022high,doury2023regional,schillinger2025enscale,rampal2026downscaling,rampal2026cordex}, and with reanalysis-driven simulations, so that these models can best benefit impact applications such as hydrology.

Overall, combining univariate BC with SR offers an affordable route to km-scale projections until well-tuned km-scale dynamical ensembles become available. These remain expensive and feasible only in some regions. Our chosen BC--SR chain is especially affordable to train because SR, the most expensive component to train in ALP-FINEv1.0, is trained once on the observationally-derived product (OBS), so that only BC must be calibrated for each new GCM--RCM simulation. Because ALP-FINEv1.0 has been presented here as a  framework rather than a fixed product, the design choices for both its BC and SR components can be revisited with novel observational products as well as generative ML methods.

\newpage

\codedataavailability{Data from MeteoSwiss Spatial Analysis (referred to as OBS throughout this study) as ground truth for training the ML models can be downloaded from MeteoSwiss Open Data Portal \newline
(\url{https://opendatadocs.meteoswiss.ch/c-climate-data/c3-ground-based-climate-data}), licensed under the Creative Commons Licence CC BY 4.0. The RegCM5.0 runs are currently being prepared for publication and will be made openly available through the Earth System Grid Federation (ESGF) archive under the CMIP6/CORDEX framework upon final quality control. A sample preprocessed dataset, precomputed metrics, post processed final projections from ALP-FINEv1.0 for a single model chain for 2081--2090, and all trained checkpoints have been uploaded to Zenodo \citep{asthana_alpfine_data_2026} and is available at the url (\url{https://doi.org/10.5281/zenodo.24281964}). In addition to the appendix section, supplementary information has been uploaded to Zenodo \url{10.5281/zenodo.25489707}, and a dedicated GitHub repository \url{https://github.com/AsthanaShivanshi/ALP-FINEv1.0} hosts the code, which shall be subject to changes pending journal revisions. A Zenodo release has also been made for the initial source code (\url{https://doi.org/10.5281/zenodo.25498049}) and shall be replaced with a newer version pending revisions for journal submission. All computations have been conducted on the Curnagl Supercomputing Cluster, DCSR, University of Lausanne. GitHub Copilot was used for modifying/debugging/refactoring/optimising code. For logging ML experiments, we used the Weights and Biases library.

With regards to writing the manuscript, we used Large Language Models (LLMs) only for language editing, reducing manuscript length and in improving syntax and readability. No scientific data or figure was generated with LLMs.}

\competinginterests{The authors declare no competing interests.}

\financialsupport{SA and TB acknowledge support from the Swiss National Science Foundation (SNSF) under Grant No. 10001754 (“RobustSR” project)}.

\authorcontribution{We use the CRediT taxonomy here for author contributions. 
SA: Data curation; Formal analysis; Investigation; Methodology; Visualisation; Writing- original draft.
TB: Conceptualisation; Funding acquisition; Methodology; Project administration; Supervision; Writing - review \& editing.
EK: Formal Analysis; Conceptualisation; Methodology; Writing – review \& editing.
SK: Conceptualisation; Methodology; Writing – review \& editing.
}

\acknowledgements{Thanks to Erika Coppola and Francesca Raffael for providing access to the EUROCORDEX CMIP6 RegCM5.0 ensemble runs. Thanks to Valérie Chavez-Demoulin, Mathieu Vrac, David Leutwyler and Jan Rajczak for providing valuable scientific inputs at various stages of the project. EK would like to that the Expertise Centre for Climate Extremes at the University of Lausanne (ECCE, UNIL). Additional thanks to my colleagues Katharina Hafner, Fangfei Lan, Filippo Quarenghi, Iat hin Tam and Milton Goméz for their help in polishing the manuscript.}

\newpage
\appendix

\section{Data preprocessing and standardisation}
\label{sec:standardation}
The area $a_{i,j}$ of each $1$ km grid cell \((i,j)\)  was approximated as
\begin{equation}
a_{i,j} = R^2 \Delta\text{lat}\Delta\text{lon}\cos(\mathrm{lat}_{i,j}^{\mathrm{rad}}),
\label{eq:area_cell}
\end{equation}
where $R$ is the Earth's radius assuming spherical shape\footnote{$6,371,000 m$, as laid down in \url{https://www.teos-10.org/pubs/gsw/html/gsw_distance.html}}, \(\Delta\mathrm{lat}\) and \(\Delta\mathrm{lon}\) denote the grid-cell dimensions in radians, and \(\mathrm{lat}_{i,j}^{\mathrm{rad}}\) is the latitude of the grid-cell centre in radians. Each coarse-grid value $X_{I,J}$ was then computed as the area-weighted average of the valid fine-resolution values \(x_{i,j}\) within the corresponding \(B \times B\) block as
\begin{equation}
X_{I,J} = \frac{
\displaystyle\sum_{i=BI}^{BI + B-1} \sum_{j=BJ}^{BJ+B-1} x_{i,j} \, a_{i,j} \, m_{i,j}
}{
\displaystyle\sum_{i=BI}^{BI+B-1} \sum_{j=BJ}^{BJ+B-1} a_{i,j} \, m_{i,j}
},
\label{eq:conservative_coarsening}
\end{equation}
where $x_{i,j}$ is the value at grid cell $(i, j)$, \(m_{i,j}\) is a binary spatial mask equal to 1 if the grid cell \((i,j)\) lies within Switzerland and 0 otherwise, and $B$ is the block size or coarsening factor. Therefore, for a coarsening factor \(B\), coarse-grid cell \((I,J)\) aggregates the fine-resolution cells with row indices from \(BI\) to \(BI+B-1\) and column indices from \(BJ\) to \(BJ+B-1\). Before training the SR models, standard z-score transformations were applied to the \(tas\) and \textit{elevation} variables,
\begin{equation}
v_{\text{scaled}} = \frac{v- \mu(v)}{\sigma(v)}
\label{eq:z_score_transform},
\end{equation}
where $\mu(v)$ and $\sigma(v)$ denote the mean and standard deviation from the training set. For the \(pr\) fields, a logarithmic transformation was first applied, followed by a z score transformation same as \(tas\)
\begin{equation}
pr_{\text{log}}  = \log\bigl(pr + \varepsilon\bigr),
\label{eq:log_transform}
\end{equation}
where $\varepsilon$ is a small positive constant to ensure that the logarithm is well defined. 

\section{ML architectures}
\label{sec:SR_architectures}

\subsection{Deterministic U-Net with skip connections}
\label{subsec:U-Net}

\begin{figure}[!htbp]
  \centering
  \makebox[\textwidth][c]{\includegraphics[width=1.06\textwidth]{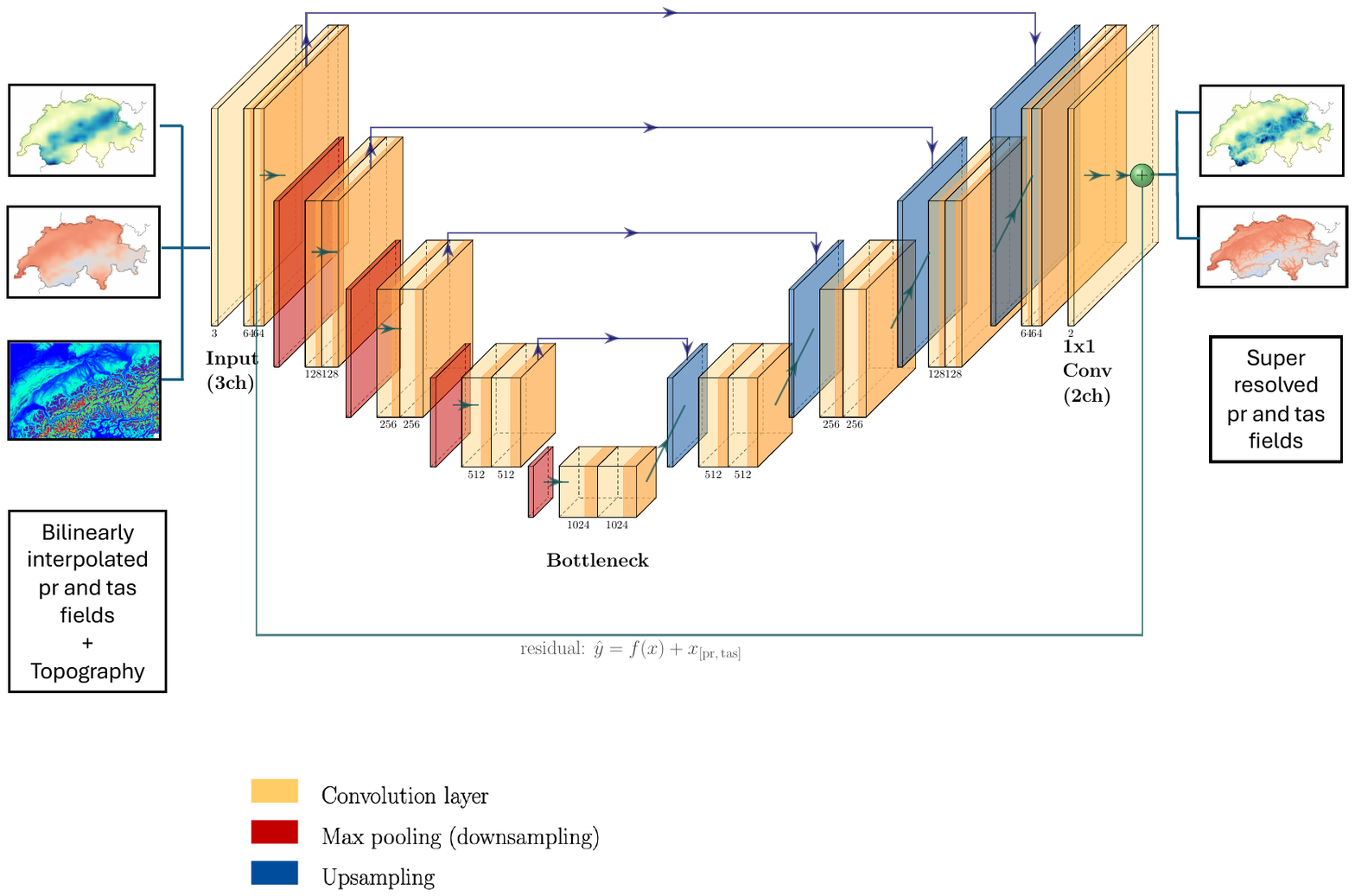}}
  \caption{U-Net architecture used in the study. Architectural diagram has been made using the PlotNeuralNet package}
  \label{fig:architecture_U-Net}
\end{figure}

The deterministic U-Net used in this study is a fully convolutional encoder-decoder network with four levels with skip connections that performs pixel-wise regression. The network is a residual model, learning corrections over the bilinearly interpolated inputs. Its encoder and decoder each consist of four blocks, with two convolutional or transpose-convolutional layers per block. It uses batch normalization and ReLU, and max pooling for downsampling of the input images (timestep frames). Four pooling operations are performed, with appropriate padding, requiring spatial dimensions to be divisible by 16 (for our 240 × 370 target grid, the width is padded from 370 to 384, for instance). After the final layer, the output is cropped back to the original size. 

The encoder has four blocks with 64, 128, 256 and 512 feature channels. Each block applies a double convolution, whose output is stored as a skip connection, followed by halving of the spatial resolution using  $2 \times 2$ max pooling. The bottleneck is a double convolution that increases the channel count from 512 to 1024. The decoder reverses this process, applying a $2\times2$ transposed convolution with stride 2 to double the spatial resolution and halving the channel count. The result is concatenated along the channel axis with the encoder skip connection at the corresponding resolutions, which gives $2\times$ the channels. A double convolution then reduces this back to the block's output channel count. Finally, a $1\times1$ convolution maps the 64 decoder channels to 2 channels. This output is a residual correction that is added to the interpolated precipitation and temperature input channels (the first two input channels), which gives the U-Net resolved fields.

\subsection{Denoising U-Net/Velocity field U-Net backbone}
\label{subsec:denoiser}
\begin{figure}[!htbp]
  \centering
  \includegraphics[width=0.75\textwidth]
{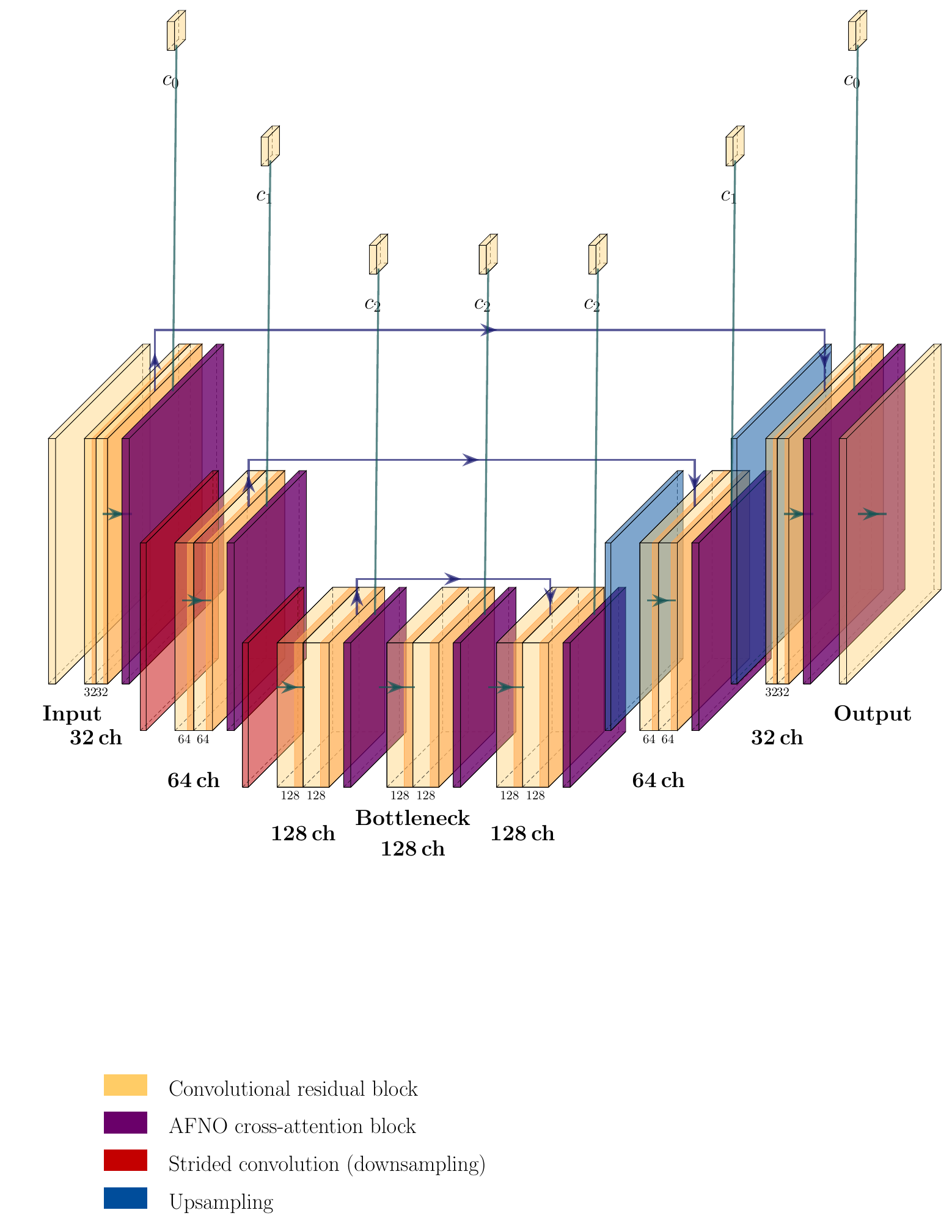}
  \caption{Generative U-Net backbone with skip connections used in this study. The residual blocks with timestep embedding with AFNO cross attention blocks, which injects multi-scale spatial context at each spatial resolution. The conditioner features are provided to the generative U-Net at full, half and quarter resolution ($c_0$, $c_1$, $c_2$). Skip connections link encoder and decoder. The encoder comprises of two residual blocks per level, and decoder has three. However, only one has been drawn here for reasons of visual simplicity. Architectural diagram has been made using the PlotNeuralNet package}
  \label{fig:denoiser}
\end{figure}

The U-Net backbone used in this study is an adapted version from \cite{tomasi2025can}, reconfigured for multi-channel generative training and sampling. Fig. \ref{fig:denoiser} lays down the architecture. The backbone U-Net takes the two-channel field (tas and pr) and returns a two-channel field of the same
size. The network has three levels with $32$, $64$ and $128$ channels respectively. Each encoder level contains two residual blocks, and each decoder level contains three. Residual blocks consist of $3\times3$ convolutions. Skip connections concatenate encoder and decoder features at each level. At each of these levels, an Adaptive Fourier Neural Operator (AFNO) cross-attention block injects conditioner feature into the backbone U-Net ($c_0$, $c_1$ and $c_2$ at the matching resolution). The conditioner thus injects the coarse
U-Net prediction and the topography at every scale.

In the DDIM, the network models the residual $r=y-\hat{y}$ between the target $y$ and the prediction $\hat{y}$ of the frozen U-Net regressor. A noisy residual $x_t=\sqrt{\bar\alpha_t}\,r+\sqrt{1-\bar\alpha_t}\,\varepsilon$, with $\varepsilon\sim\mathcal{N}(0,I)$, is built using a cosine noise schedule with $1000$ steps and an integer timestep $t$ drawn uniformly at random. The network
predicts the velocity-parametrised variable $v=\sqrt{\bar\alpha_t}\,\varepsilon-\sqrt{1-\bar\alpha_t}\,r$. 

In the CFM model, the network, rather than iterative denoising of the residuals, instead models the target field $y$ directly. A point on a straight path $x_t=(1-t)\,x_0+t\,y$ between Gaussian noise $x_0\sim\mathcal{N}(0,I)$ and the target is built at a continuous time $t\in[0,1]$. The network predicts the velocity $u_t=y-x_0$ that
moves $x_t$ along the path. At inference, samples are obtained by integrating the learned velocity field from $t=0$ to $t=1$ with a fourth-order Runge--Kutta (rk4) solver, starting from Gaussian
noise, conditioned on the context encoder architecture shown in Fig. \ref{fig:conditioner}.

\subsection{Adaptive Fourier Neural Operator (AFNO) conditioner}
\label{subsec:conditioner}

\begin{figure}[!htbp]
  \centering
  \includegraphics[width=0.95\textwidth]{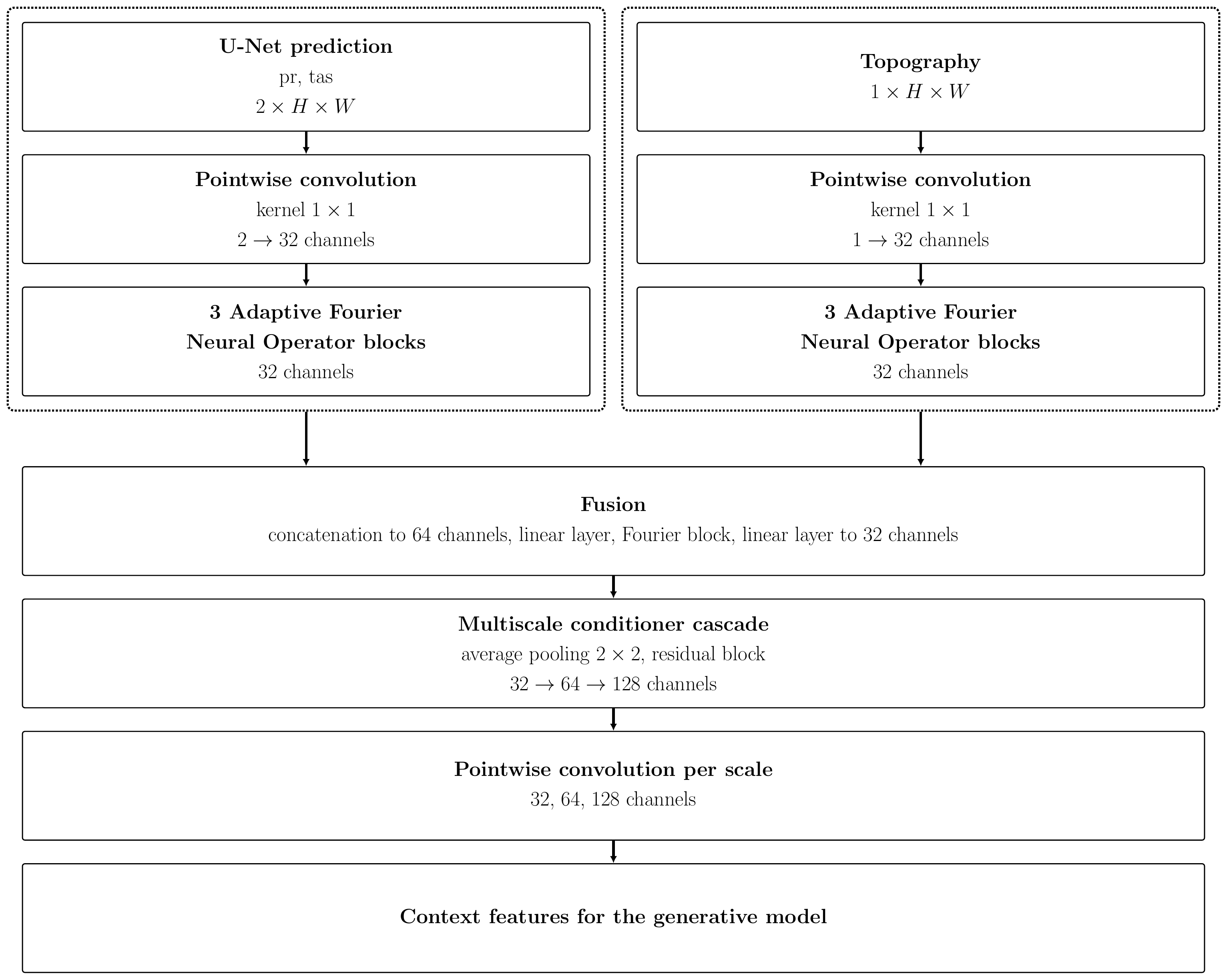}
  \caption{AFNO context conditioner used this study. }
  \label{fig:conditioner}
\end{figure}

The Fig. \ref{fig:conditioner} shows architecture of the conditioner used for training both the generative models. It takes two inputs on the model grid of size H $\times$ W ($240\times370$), namely the predicted fields from the frozen U-Net regressor (2 channels) and topography (static, single channel). A pointwise convolution first maps the input to 32 feature channels. Three Adaptive Fourier Neural Operator (AFNO) blocks then process these features. An AFNO block mixes information across the whole domain in the Fourier domain, so each location can use large-scale context. It has two residual sub-layers. In the first layer, the features are transformed to the Fourier domain with a 2D FFT. The channels are split into 8 groups, and each group is mixed at every frequency by a small two-layer network. The result is transformed back with the inverse Fourier transform. In the second layer, a pointwise feed-forward network expands the channels by a factor of four and projects them back. The feature maps of the two branches are concatenated and passed through a linear layer, one AFNO block, and a linear layer again, reducing them to 32 channels. The fused features are then downsampled twice by average pooling. The final feature maps have 32, 64 and 128 channels at full, half and quarter resolution respectively. A pointwise convolution at each of these scales produces the context features, injected into the corresponding levels of the denoiser/velocity field U-Net. The conditioner is trained jointly with the network, and the pre-trained U-Net is frozen.

\clearpage
\section{Pixel-wise bias correction (BC) approaches}
\label{sec:appendix_bc}
This section provides a brief description of the three BC methods in this study. For a more detailed theoretical description, see~\citet{franccois2020multivariate}.

\subsection{Empirical Quantile Mapping (EQM)}
\label{subsubsec:bc_eqm}
EQM estimates the differences between corresponding quantiles of the modelled and observed distributions and applies quantile-dependent corrections to projections.
For each day of the year $d$, samples for all calibration years (1981--2010) are pooled within a $\pm 45$-day seasonal window $W_d$ defined as,

\begin{equation}
W_d = \left\{ t \in \mathcal{T}_{\mathrm{cal}} \;:\; \min\big(|\mathrm{doy}(t)-d|,\ 366-|\mathrm{doy}(t)-d|\big) \le 45 \right\},
\label{eq:window}
\end{equation}

 where \(\mathcal{T}_{\mathrm{cal}}\) denotes the dates in the calibration period and $d$ is the $\mathrm{doy}(t) \in \{1, \ldots, 366\}$ is the day of the year corresponding to time $t$. From the samples pooled within $W_d$, empirical quantiles of the modelled and observed distributions are derived at $99$ quantile levels $\tau_k \in  \left\{0.01, \ldots, 0.99 \right\}$ by,
 
\begin{equation}
\hat{x}_{\mathrm{mod}}(\tau_k,d) = \hat{F}^{-1}_{\mathrm{mod},d}(\tau_k), \qquad
\hat{x}_{\mathrm{obs}}(\tau_k,d) = \hat{F}^{-1}_{\mathrm{obs},d}(\tau_k),
\label{eq:quantiles}
\end{equation}

where \(\hat{F}_{\mathrm{mod},d}\) and \(\hat{F}_{\mathrm{obs},d}\) denote the empirical CDFs of the modelled and observed samples, respectively. The additive correction, $\Delta(\tau_k,d)=\hat{x}_{\mathrm{obs}}(\tau_k,d)-\hat{x}_{\mathrm{mod}}(\tau_k,d)$, is defined at these 99 levels \citep{feigenwinter2018exploring}. For a modelled projection value $x_{\mathrm{mod}}^{p}(t)$, with $d$= $\mathrm{doy}(t)$, the corresponding quantile level within the modelled reference-period distribution is obtained as,

\begin{equation}
\hat{\tau}(t) = \hat{F}_{\mathrm{mod},d}\!\left(x_{\mathrm{mod}}^{p}(t)\right)
\label{eq:cdf}
\end{equation}
Because the correction is defined over the probability range \([0.01,0.99]\), probability levels outside this interval are assigned to the nearest boundary,

\begin{equation}
\hat{\tau}(t) \leftarrow \mathrm{clip}\big(\hat{\tau}(t),\ 0.01,\ 0.99\big).
\end{equation}

Here, $\hat{F}_{\mathrm{mod},d}$ is evaluated on a $101$-point grid ranging from $0$ to $1$ in increments of $0.01$, and the values beyond the 1st and 99th percentiles receive the values estimated at these percentiles. The bias-corrected value is then obtained by applying the additive correction function separately to each variable,

\begin{equation}
x_{\mathrm{mod}}^{p,\mathrm{BC}}(t) = x_{\mathrm{mod}}^{p}(t) + \Delta\big(\hat{\tau}(t),\, d\big),
\label{eq:apply}
\end{equation}
where \(\Delta(\tau,d)\) denotes the additive difference between the observed and modelled quantiles at probability level \(\tau\) for day of the year \(d\).

\subsection{Cumulative Distribution Function Transform (CDF-t)}
\label{subsubsec:bc_cdft}
CDF-t \citep{robin2019multivariate} is a univariate bias-correction method that accounts for changes in the shape of the modelled CDF between the reference and correction periods. For a given variable, grid cell, and day of the year $d$, the ECDFs of both the correction and projection periods can be written as, 

\begin{equation}
F_{\mathrm{mod},h,d}(x) = P\big(x_{\mathrm{mod}}^{h}(W_d) \le x\big), \qquad
F_{\mathrm{mod},p,d}(x) = P\big(x_{\mathrm{mod}}^{p}(\cdot,d) \le x\big),
\label{eq:cdfs}
\end{equation}

where the subscripts \(h\) and \(p\) denote the historical and projection periods, respectively, and \(W_d\) is the seasonal window centered on \(d\). CDF-t first derives a transfer function that maps the modelled historical distribution onto the modelled projection distribution, i.e.,

\begin{equation}
T_{h\to p,d}(x) = F^{-1}_{\mathrm{mod},p,d}\Big(F_{\mathrm{mod},h,d}(x)\Big).
\label{eq:cdft-transfer}
\end{equation}

This univariate transfer function is then applied to historical observations to obtain a sample representing the corresponding observational distribution for the projection period (future ``observations''), 

\begin{equation}
x_{\mathrm{obs}}^{h\to p}(t) = T_{h\to p,d}\big(x_{\mathrm{obs}}^{h}(t)\big), \qquad t \in W_d.
\label{eq:cdft-transport}
\end{equation}

The ECDF of the resulting transported observational sample provides an estimate of the observational distribution for the projection period. Each modelled value $x_{\mathrm{mod}}^{p}(t)$ in the projection period is then corrected by quantile mapping it onto this future "observed" distribution,

\begin{equation}
\hat{F}_{\mathrm{obs},p,d}(x) = P\big(x_{\mathrm{obs}}^{h\to p}(W_d) \le x\big).
\label{eq:cdft-estimated-cdf}
\end{equation}
\begin{equation}
x_{\mathrm{mod}}^{p,\mathrm{BC}}(t) = \hat{F}^{-1}_{\mathrm{obs},p,d}\Big(F_{\mathrm{mod},p,d}\big(x_{\mathrm{mod}}^{p}(t)\big)\Big).
\label{eq:cdft-corr}
\end{equation}

In this way, CDF-t accounts for the distributional changes simulated by the model between the historical and projection periods. The Python package SBCK was used for implementation.

\subsection{dynamical Optimal Transport Correction (dOTC)}
\label{subsubsec:bc_dotc}
 
The dOTC method \citep{robin2019multivariate} is a multivariate, change-preserving bias correction approach based on optimal transport. It jointly corrects marginal distributions and intervariable dependence by estimating an optimal transport plan that transfers the probability mass between joint distributions while minimising the squared Euclidean distance between the original and corrected values, likewise accounting for changes in the modelled distribution. For each grid cell, the bivariate modelled and observed vectors during the calibration period are defined by,

$$\mathbf{x}_{\mathrm{mod}}^{h}(t) = \big(x_{\mathrm{mod}}^{h,tas}(t), x_{\mathrm{mod}}^{h,pr}(t)\big), \qquad \text{and} \qquad\mathbf{x}_{\mathrm{obs}}^{h}(t) = \big(x_{\mathrm{obs}}^{h,tas}(t), x_{\mathrm{obs}}^{h,pr}(t)\big).$$
The corresponding modelled vector for the projection period is 
$$\mathbf{x}_{\mathrm{mod}}^{p}(t) = \big(x_{\mathrm{mod}}^{p,tas}(t), x_{\mathrm{mod}}^{p,pr}(t)\big).$$ 

For a given day of the year \(d\), the empirical joint distributions associated with these vectors are denoted by,

\begin{equation}
\mu_{h, d} = \mathrm{Law}\big(\mathbf{x}_{\mathrm{mod}}^{h}(W_d)\big), \qquad
\nu_{h, d} = \mathrm{Law}\big(\mathbf{x}_{\mathrm{obs}}^{h}(W_d)\big), \qquad
\mu_{p, d} = \mathrm{Law}\big(\mathbf{x}_{\mathrm{mod}}^{p}(\cdot,d)\big),
\label{eq:dotc-dists}
\end{equation}

where \(\mathrm{Law}(\cdot)\) denotes the empirical joint probability distribution of the corresponding bivariate sample, and \(W_d\) is the seasonal window centred on \(d\). The change in the modelled joint distribution between the historical and projection periods is represented by  \(\pi_{h\rightarrow p,d}\), obtained by minimising the expected quadratic transport cost: 

\begin{equation} 
\pi_{h\rightarrow p,d} = \underset{ \pi\in\Pi\left(\mu_{h,d},\mu_{p,d}\right) }{\arg\min} \int \left\| \mathbf{x}-\mathbf{y} \right\|_2^2 \,\mathrm{d}\pi(\mathbf{x},\mathbf{y}), \label{eq:dotc-transport1} 
\end{equation} 

where \(\Pi\left(\mu_{h,d},\mu_{p,d}\right)\) denotes the set of transport plans with marginals \(\mu_{h,d}\) and \(\mu_{p,d}\). This change is transferred to the observations through a second optimal transport plan, $\pi_{o,d}\in\Pi(\nu_{h,d},\mu_{h,d})$. For each $t\in W_d$, a modelled vector $\tilde{\mathbf{x}}(t)\sim\pi_{o,d}(\cdot\mid\mathbf{x}_{\mathrm{obs}}^{h}(t))$ and its projected counterpart $\tilde{\mathbf{x}}'(t)\sim\pi_{h\rightarrow p,d}(\cdot\mid\tilde{\mathbf{x}}(t))$ are drawn, and the observed vector is displaced by the corresponding simulated change, rescaled by the ratio of observed to modelled standard deviations,

\begin{equation}
\mathbf{x}_{\mathrm{obs}}^{h\rightarrow p}(t)=\mathbf{x}_{\mathrm{obs}}^{h}(t)+D\big(\tilde{\mathbf{x}}'(t)-\tilde{\mathbf{x}}(t)\big),\qquad D=\mathrm{diag}\big(\sigma_{\mathrm{obs},d}/\sigma_{\mathrm{mod},d}\big),
\label{eq:dotc-transport2}
\end{equation}

The empirical joint distribution of the transported observations then provides an estimate of the observational joint distribution for the projection period,

\begin{equation}
\hat{\nu}_{p, d} = \mathrm{Law}\big(\mathbf{x}_{\mathrm{obs}}^{h\to p}(W_d)\big).
\label{eq:dotc-estimated-dist}
\end{equation}

Finally, the modelled vectors from the projection period are corrected by conditionally sampling from the optimal transport plan between the modelled projection-period distribution \(\mu_{p,d}\) and the estimated observational distribution \(\widehat{\nu}_{p,d}\),

\begin{equation} 
\mathbf{x}_{\mathrm{mod}}^{p,\mathrm{BC}}(t) \sim \pi_{p,d} \left( \cdot \mid \mathbf{x}_{\mathrm{mod}}^{p}(t) \right), \qquad d=\operatorname{doy}(t), \label{eq:dotc-correction} 
\end{equation} 

where \(\pi_{p,d}\in \Pi\left(\mu_{p,d},\widehat{\nu}_{p,d}\right)\) denotes the optimal transport plan between the modelled and estimated observational distributions for the projection period. Analogously to the transport between the historical and projection model distributions, \(\pi_{p,d}\) is obtained by minimising the expected quadratic transport cost,

\begin{equation} \pi_{p,d} = \underset{ \pi\in\Pi\left(\mu_{p,d},\widehat{\nu}_{p,d}\right) }{\arg\min} \int \left\| \mathbf{x}-\mathbf{y} \right\|_2^2 \,\mathrm{d}\pi(\mathbf{x},\mathbf{y}), \label{eq:dotc-final-plan} 
\end{equation} 

where \(\Pi\left(\mu_{p,d},\widehat{\nu}_{p,d}\right)\) is the set of transport plans with marginals \(\mu_{p,d}\) and \(\widehat{\nu}_{p,d}\). The bias-corrected vector is then sampled from the conditional distribution induced by \(\pi_{p,d}\), given the corresponding modelled projection-period vector.

In this study, dOTC was implemented with the Python SBCK package. Further details on the method are provided in Appendix~C of \citet{franccois2020multivariate}.

\section{Evaluation metrics}
\label{sec:eval}

\subsection{Paired evaluation metrics}
\label{subsec:SR_Metrics}

Let \(M\) denote the number of stochastic ensemble members generated by the SR model. We use \(M=10\) for both DDIM and CFM. The index \(m=1,\ldots,M\) identifies an individual ensemble member.

\subsubsection{Mean Absolute Error (MAE)}
\label{subsubsec:mae}

For a given daily field and, where applicable, ensemble member, the MAE can be written 
\begin{equation}
\mathrm{MAE} = \frac{1}{N}\sum_{i=1}^{N}|p_i - o_i|,
\end{equation}

where \(p_i\) and \(o_i\) denote the predicted and observed values respectively, at pixel \(i\), and \(N\) is the number of pixels. The MAE is calculated separately for each daily field and, for the generative models, each ensemble member, followed by temporal averaging.

\subsubsection{Root Mean Squared Error (RMSE)}
\label{subsubsec:rmse}

For a given daily field/ensemble member, the RMSE is calculated over the \(N\) valid pixels as,

\begin{equation}
\mathrm{RMSE} = \sqrt{\frac{1}{N}\sum_{i=1}^{N}(p_i - o_i)^2}
\end{equation}

where \(p_i\) and \(o_i\) denote the predicted and observed values, respectively, at pixel \(i\), and \(N\) is the number of pixels.

\subsubsection{Structural Similarity Index Measure (SSIM)}
\label{subsubsec:ssim}

The SSIM (\cite{wang2004image}; \cite{nilsson2020understanding}) is a "paired" image quality metric measuring the similarity between a predicted frame and its corresponding target frame. For two local windows, it is written as, 

\begin{equation}
\text{SSIM}(x, y) = \frac{(2 \mu_x \mu_y + C_1)(2 \sigma_{xy} + C_2)}{(\mu_x^2 + \mu_y^2 + C_1)(\sigma_x^2 + \sigma_y^2 + C_2)}
\label{eq:ssim}
\end{equation}

where $x$ and $y$ are the predicted and target local windows respectively, $\mu_x$, $\mu_y$ are the mean intensities of $x$ and $y$, $\sigma_x^2$, $\sigma_y^2$ are the variances of $x$ and $y$, $\sigma_{xy}$ is the covariance between $x$ and $y$, $C_1, C_2$ are small constants stabilising the calculation when the denominator is close to 0. We implemented SSIM using default settings with the Python package skimage and use the  \textit{metrics.structural\_similarity} function.

\subsubsection{Continuous Ranked Probability Score (CRPS)}
\label{subsubsec:crps}

For day \(t\) and pixel \(i\), let \(y_{t,i}\) denote the observation and \(\{x_{t,m,i}\}_{m=1}^{M}\) the predictive ensemble. The empirical ensemble CRPS is defined as,

\begin{equation}
\mathrm{CRPS}_{t, i} = \frac{1}{M}\sum_{m=1}^{M}|x_{t, m,i} - y_{t, i}| - \frac{1}{2M^2}\sum_{m=1}^{M}\sum_{m'=1}^{M}|x_{t, m,i} - x_{t, m',i}|.
\label{eq:crps_formulation}
\end{equation}

The first term measures the mean absolute error between the ensemble members and the observation. The second term accounts for ensemble spread through the mean pairwise distance between ensemble members. The CRPS is averaged over the \(N\) valid grid cells,

\begin{equation}
\mathrm{CRPS}_{t} = \frac{1}{N} \sum_{i=1}^{N} \mathrm{CRPS}_{t,i}. \label{eq:crps_daily}
\end{equation} 

The value is obtained by averaging the daily scores over the \(T\) test days, i.e.,

\begin{equation}
\mathrm{CRPS}_{\text{mean}} = \frac{1}{T}\sum_{t=1}^{T}\mathrm{CRPS}_t.
\end{equation}

We use the Python package  \textit{properscoring} and use \textit{crps\_ensemble} function.

\subsubsection{Power Spectra and Radially Averaged Log Spectral Distance (RALSD)}
\label{subsubsec:rapsd_ralsd}

For each two-dimensional (2D) field $I(x,y)$ with dimensions $H \times W$ ($240 \times 370$ for this study), we first set grid cells outside Switzerland to the mean of the valid cells, subtract the spatial mean and apply a 2Ddiscrete Fast Fourier Transform (FFT),

\begin{equation}
    \hat{I}(k_x, k_y) = \mathrm{FFT}_2\big[I(x,y) - \bar{I}\big],
\end{equation}

where \(\bar{I}\) denotes the spatial mean over the valid pixels. Assigning this value to pixels outside Switzerland ensures that these cells are set to zero after mean removal. The corresponding 2D power spectrum is defined as,

\begin{equation}
    P_{2\text{D}}(k_x,k_y) = |\hat{I}(k_x,k_y)|^2 / (HW).
\end{equation}

This two-dimensional spectrum is then averaged over concentric annular bins of constant radial spatial frequency,

\begin{equation}
    k = \sqrt{k_x^2+k_y^2},
    \end{equation}
where $k_x$ and $k_y$ are the spatial frequencies along the two grid dimensions, expressed in cycles per grid spacing. The resulting one-dimensional radially averaged power spectral density (RAPSD) is

\begin{equation}
    \mathrm{RAPSD}(k_i) \equiv P(k_i) = \frac{1}{|B_i|} \sum_{(k_x, k_y) \in B_i} P_{2\text{D}}(k_x, k_y),
\end{equation}

where $B_i$ denotes the set of Fourier modes contained in the \(i\)-th radial-frequency bin and $|B_i|$ is the corresponding number of modes. The spatial wavelength associated with radial spatial frequency $k$ is

\begin{equation}
    \lambda = \Delta x / k,
\end{equation}

where $\Delta x$ = 1 km is the grid spacing.  The spectral estimation procedure differs between the two evaluation setups. In the ``paired'' setup, a 2D FFT is taken via \textit{numpy.fft.rfft2}, and the radial spatial frequencies are grouped into 120 equal-width bins spanning $[0, k_{\max}]$. In the ``unpaired'' setup, each field is mean-subtracted, the full 2D FFT is again computed via \texttt{numpy.fft.fft2}, and the spectral power is averaged over integer-valued radial rings \(r=0,\ldots,119\), with \(k=r/240\). For precipitation, days with a domain-mean value below \(0.05\,\mathrm{mm\,day^{-1}}\) are excluded from the unpaired evaluation. Daily 1D spectra are averaged across all valid days in the test period (and across all samples for the generative models). The RALSD (in dB) is then computed as the root-mean-square logarithmic distance  between the time-averaged modelled spectrum $P_m$ and observed (OBS) spectrum $P_o$ across $N$ wavelength bins:

\begin{equation}
    \mathrm{RALSD} = \sqrt{\frac{1}{N}\sum_{i=1}^{N}
    \left[10\log_{10}\!\left(\frac{P_m(\lambda_i)}{P_o(\lambda_i)}\right)\right]^{2}}.
\end{equation}

Larger values indicate either over- or under-estimation of spatial variance at specific scales. 
\subsubsection{Probability Integral Transform Distance (PITD)}
\label{subsubsec:pitd}

The PITD \citep{gneiting2007probabilistic}) assesses the probabilistic calibration of ensembles. For each day \(t\) and pixel \(i\), the predictive distribution is represented by \(M=10\) ensemble members for the generative model and \(M=1\) member for the deterministic (degenerate) model. The randomised Probability Integral Transform (PIT) is defined as,
\[
\mathrm{PIT}_{t, i} = F^-_{t, i} + U_{t, i} \bigl(F^+_{t, i} - F^-_{t, i} \bigr), \qquad U_{t, i} \sim \mathcal{U}(0,1),
\]
where,
\[
F^-_{t, i} = \frac{1}{M}\sum_{m=1}^{M}\mathbf{1}\bigl(x_{t, m,i} < y_{t, i} \bigr),
\qquad
F^+_{t, i} = \frac{1}{M}\sum_{m=1}^{M}\mathbf{1}\bigl(x_{t, m,i} \le y_{t, i}\bigr).
\]
Here, \(x_{t, m,i}\) is the prediction from ensemble member \(m\) at pixel \(i\) for day $t$ and \(y_{t, i} \) is the corresponding observation. Note that \(U_{t, i} \) is reproducibly drawn from \([0,1]\). For each day $t$, the PIT values from the \(N\) grid cells are assigned to \(B=20\) equal-width bins covering \([0,1]\). Let \(h_{t,b}\) denote the number of PIT values in bin \(b\). The empirical probability associated with bin \(b\) is
\[
p_{t, b} = \frac{h_{t, b}}{\sum_{j=1}^{B} h_{t, j}},
\]
and the probability expected in each bin under a uniform PIT distribution is $u_b = 1/B$. The PITD for day $t$ is defined as the RMSE between the empirical and uniform bin probabilities,

\begin{equation}
\mathrm{PITD}_t = \sqrt{\frac{1}{B}\sum_{b=1}^{B}(p_b - u_b)^2}.
\label{eq:pitd_rmse_gridcell}
\end{equation}

\subsection{``Unpaired''-evaluation metrics for Bias correction + Super Resolution}
\label{subsec:SR_BC_metrics}

\subsubsection{Mean Bias Error (MBE)} \label{subsubsec:mbe} 

For grid cell \(i\),

\begin{equation} \mathrm{MBE}_i = \frac{1}{T} \sum_{t=1}^{T} \left( \overline{x}_{t,i}^{\,\mathrm{mod}} - x_{t,i}^{\,\mathrm{obs}} \right), 
\label{eq:mbe} \end{equation} 

\(T\) is the number of days, \(x_{t,i}^{\,\mathrm{obs}}\) is the observed value at pixel \(i\) and day \(t\), and \(\overline{x}_{t,i}^{\,\mathrm{mod}}\) denotes the corresponding modelled ensemble mean. The MBE is then spatially averaged over the \(N\) valid grid cells,

\begin{equation} 
\mathrm{MBE} = \frac{1}{N} \sum_{i=1}^{N} \mathrm{MBE}_i. \label{eq:spatial_mbe} \end{equation} 

\subsubsection{Perkins Skill Score (PSS)}
\label{subsubsec:Perkins}
The Perkins Skill Score \citep{perkins2007evaluation} measures the overlap between two probability distributions,

\begin{equation}
\mathrm{PSS} = \sum_{i=1}^{n} \min\left(Z_{m,i}, Z_{0,i}\right),
\label{eq:pss}
\end{equation}

where $n$ is the number of bins (=$50$ used in this study), and  $Z_{m,i}$ and $Z_{o,i}$ denote the relative frequencies in bin $i$ for the modelled and observed PDFs, respectively.

\subsubsection{Lag-One autocorrelation} 
\label{subsubsec:acf}

The lag-one Pearson autocorrelation function (ACF) measures the temporal persistence of daily values at each grid cell. The ACF here is computed from the deseasonalised daily time series of the ensemble mean for each individual model chain, and then averaged. For grid cell \(i\) and run \(g\), it is defined as,

\begin{equation} 
\rho_{i,g}(1) = \operatorname{corr}_{\mathrm{Pearson}} \left( x'_{t,i,g}, x'_{t-1,i,g} \right), \label{eq:lag1_acf}
\end{equation} 

where \(x'_{t,i,g}\) denotes the deseasonalised ensemble-mean value at time \(t\), grid cell \(i\), and GCM-driven run \(g\), computed using \textit{scipy.stats.pearsonr}.

The signed difference between the run-averaged modelled autocorrelation and the observed autocorrelation is subsequently averaged over the \(N\) valid grid cells: 

\begin{equation} 
\Delta\mathrm{ACF} = \frac{1}{N} \sum_{i=1}^{N} \left( \overline{\rho}_{i}^{\,\mathrm{mod}}(1) - \rho_{i}^{\mathrm{obs}}(1) \right)\label{eq:acf_difference} 
\end{equation}

\subsubsection{Pixelwise temporal intervariable dependence} \label{subsubsec:temporal_intervariable_dependence} 

We calculate for each grid cell, the Spearman's rank correlation between daily \(tas\) and  \(pr\). For each grid cell \(i\), season \(s\), and GCM-driven run \(g\), the correlation is defined as 
\begin{equation} 
\rho_{S,i,s,g}^{\mathrm{temp}} = \operatorname{corr} \left[ \operatorname{rank} \left( tas_{t,i,s,g} \right), \operatorname{rank} \left( pr_{t,i,s,g} \right) \right], \label{eq:temporal_spearman} 
\end{equation} 

where the ranks and correlation are computed over all valid days \(t\) within season \(s\), using the ensemble-mean time series of each individual GCM-driven run. The absolute difference between the run-averaged modelled correlation and the observed correlation is subsequently averaged over the \(N\) valid grid cells and the four seasons, 

\begin{equation} 
\left|\Delta\rho_S^{\mathrm{temp}}\right| = \frac{1}{4N} \sum_{s=1}^{4} \sum_{i=1}^{N} \left| \overline{\rho}_{S,i,s}^{\,\mathrm{mod,temp}} - \rho_{S,i,s}^{\,\mathrm{obs,temp}} \right|
\label{eq:temporal_spearman_difference} 
\end{equation}

Lower values indicate closer agreement with the observed seasonal temporal dependence between \(tas\) and \(pr\), with zero indicating identical seasonal Spearman correlation maps.

\subsubsection{Spatial univariate consistency}
\label{subsubsec:spatial_autocorr}

Spatial univariate dependence is assessed using Spearman's rank correlation between pairs of grid cells separated by a spatial lag. For each variable \(v\in\{tas,pr\}\), let \(x_{\mathrm{obs},t,i,j}^{v}\) and \(x_{\mathrm{mod},t,i,j}^{v,m}\) denote the observed and modelled values, at grid cell \((i,j)\) and day \(t\), and, for the modelled fields, model realisation \(m\). Furthermore, let \(c_{i,j}\) denote the coordinates of the centre of grid cell \((i,j)\). For a spatial-lag bin centred on \(h\), let 

\begin{equation} 
\mathcal{P}(h) = \left\{ \big((i,j),(i',j')\big): \left\|c_{i,j}-c_{i',j'}\right\| \in\mathcal{B}_h \right\} 
\label{eq:spatial_pairs} 
\end{equation} 
denote the set of grid-cell pairs whose distance lies within the corresponding distance bin \(\mathcal{B}_h\). For each day, two vectors are constructed using the values at the first and second grid cells of all pairs in \(\mathcal{P}(h)\): 
\begin{equation} \mathbf{x}_{\mathrm{obs},t,1}^{v}(h) = \left\{ x_{\mathrm{obs},t,i,j}^{v}: \big((i,j),(i',j')\big)\in\mathcal{P}(h) \right\}, \qquad \mathbf{x}_{\mathrm{obs},t,2}^{v}(h) = \left\{ x_{\mathrm{obs},t,i',j'}^{v}: \big((i,j),(i',j')\big)\in\mathcal{P}(h) \right\}. 
\label{eq:spatial_vectors_obs} 
\end{equation} 

The corresponding vectors \(\mathbf{x}_{\mathrm{mod},t,1}^{v,m}(h)\) and \(\mathbf{x}_{\mathrm{mod},t,2}^{v,m}(h)\) are constructed analogously for each model realisation. The spatial rank-autocorrelation coefficients are then defined as 

\begin{equation} 
\rho_{\mathrm{obs},S}^{v}(t,h) = \operatorname{corr}_{\mathrm{Spearman}} \left[ \mathbf{x}_{\mathrm{obs},t,1}^{v}(h), \mathbf{x}_{\mathrm{obs},t,2}^{v}(h) \right], \label{eq:spatial_rank_corr_obs} 
\end{equation} 

\begin{equation} 
\rho_{\mathrm{mod},S}^{v,m}(t,h) = \operatorname{corr}_{\mathrm{Spearman}} \left[ \mathbf{x}_{\mathrm{mod},t,1}^{v,m}(h), \mathbf{x}_{\mathrm{mod},t,2}^{v,m}(h) \right]. \label{eq:spatial_rank_corr_mod} 
\end{equation} 

Because the simulations and OBS are in the ``unpaired'' setup, the distributions of \(\rho_{\mathrm{mod},S}^{v,m}(t,h)\) and \(\rho_{\mathrm{obs},S}^{v}(t,h)\) are compared.

\subsubsection{Intervariable dependence in space}
\label{subsubsec:spatial_intervariable_spearman}
Spatial intervariable dependence is assessed using Spearman's rank correlation between  \(tas\) and \(pr\) across all valid grid cells for each timestep individually. For each ALP-FINEv1.0 model combination and realisation \(m=1,\ldots,M\), we consider a sequence of \(T\) daily fields. Consequently, \(M=3\) for deterministic methods and \(M=30\) for generative methods. For a given day \(t\), the ground truth \(tas\)  and \(pr\) fields over the \(N\) valid grid cells are represented by the spatial vectors 

\begin{equation} 
\mathbf{x}_{\mathrm{obs},t}^{tas} = \left( x_{\mathrm{obs},t,i_1,j_1}^{tas}, 
\ldots, x_{\mathrm{obs},t,i_N,j_N}^{tas} \right), 
\qquad \mathbf{x}_{\mathrm{obs},t}^{pr} = \left( x_{\mathrm{obs},t,i_1,j_1}^{pr}, \ldots, x_{\mathrm{obs},t,i_N,j_N}^{pr} \right), \label{eq:spatial_intervariable_vectors_obs} 
\end{equation} 
where \((i_n,j_n)\), \(n=1,\ldots,N\), denotes the indices of the \(n\)-th valid grid cell. The corresponding modelled fields for realisation \(m\) are represented by \begin{equation} 
\mathbf{x}_{\mathrm{mod},t}^{tas,m} = \left( x_{\mathrm{mod},t,i_1,j_1}^{tas,m}, 
\ldots, x_{\mathrm{mod},t,i_N,j_N}^{tas,m} \right), 
\qquad \mathbf{x}_{\mathrm{mod},t}^{pr,m} = \left( x_{\mathrm{mod},t,i_1,j_1}^{pr,m}, \ldots, x_{\mathrm{mod},t,i_N,j_N}^{pr,m} \right). \label{eq:spatial_intervariable_vectors_mod} 
\end{equation} 
For each day \(t\), the spatial intervariable dependence between \(tas\) and \(pr\) is quantified by computing Spearman's rank correlation across the \(N\) valid grid cells. For OBS, the coefficient is defined as 
\begin{equation} \rho_{\mathrm{obs},S}^{\mathrm{spat}}(t) = \operatorname{corr}_{\mathrm{Spearman}} \left[ \mathbf{x}_{\mathrm{obs},t}^{tas}, \mathbf{x}_{\mathrm{obs},t}^{pr} \right], 
\label{eq:spatial_intervariable_obs} 
\end{equation} 

whereas, for model realisation \(m\), it is defined as 
\begin{equation} \rho_{\mathrm{mod},S}^{\mathrm{spat},m}(t) = \operatorname{corr}_{\mathrm{Spearman}} \left[ \mathbf{x}_{\mathrm{mod},t}^{tas,m}, \mathbf{x}_{\mathrm{mod},t}^{pr,m} \right]. 
\label{eq:spatial_intervariable_mod} 
\end{equation} 

Because the model simulations and OBS are not temporally paired, the distributions of \(\rho_{\mathrm{mod},S}^{\mathrm{spat},m}(t)\) and \(\rho_{\mathrm{obs},S}^{\mathrm{spat}}(t)\) are compared. 

\subsubsection{Trends}
\label{subsubsec:trend}

We calculate trends as the spatio-temporal 30 year mean differences ($\Delta$) between 2070-2099 and historical reference period (1981-2010). It is assumed that the coarse model trends (from RegCM5.0) are accurate and the changes are expressed as absolute differences for \(tas\) and relative differences for \(pr\) fields respectively, 

\begin{equation}
    \label{eq:trend}
    \%\,\text{change in trend} = \frac{\overline{X}_{2070\text{--}2099}^{\text{scenario}} - \overline{X}_{1981\text{--}2010}^{\text{historical}}}{\overline{X}_{1981\text{--}2010}^{\text{historical}}} \times 100
\end{equation}

\clearpage
\section{Metrics table}
\label{sec:Results_Tables}

\begin{table}[ht]
    \centering
    \setlength{\tabcolsep}{8pt}
    \caption{Super-resolution test-set metrics (for the generative models, image quality metrics are averaged over the ensemble members). Arrows indicate whether lower ($\downarrow$) or higher ($\uparrow$) is better. All values have been rounded off to 3 decimal places.}
    \label{tab:Cobweb_SR_Metrics}
    \begin{tabular}{llrrrrrr}
        Model & Variable & $\downarrow$ CRPS & $\uparrow$ SSIM & $\downarrow$ RMSE & $\downarrow$ MAE & $\downarrow$ PITD & $\downarrow$ RALSD \\
        Bicubic  & precip & 0.347 & 0.997 & 0.618 & 0.347 & 0.107 & 3.572 \\
        Bilinear & precip & 0.411 & 0.997 & 0.716 & 0.411 & 0.118 & 3.699 \\
        CFM      & precip & 0.130 & 0.999 & 0.438 & 0.251 & 0.047 & 3.433 \\
        Coarse   & precip & 0.508 & 0.995 & 0.892 & 0.508 & 0.102 & 3.985 \\
        DDIM     & precip & 0.131 & 0.998 & 0.443 & 0.260 & 0.064 & 6.572 \\
        U-Net    & precip & 0.187 & 0.999 & 0.297 & 0.187 & 0.178 & 0.868 \\

        Bicubic  & temp   & 1.297 & 0.850 & 1.860 & 1.297 & 0.150 & 13.678 \\
        Bilinear & temp   & 1.347 & 0.845 & 1.914 & 1.347 & 0.150 & 13.868 \\
        CFM      & temp   & 0.138 & 0.992 & 0.327 & 0.246 & 0.048 & 0.133 \\
        Coarse   & temp   & 1.363 & 0.834 & 1.967 & 1.363 & 0.150 & 7.188 \\
        DDIM     & temp   & 0.137 & 0.992 & 0.315 & 0.238 & 0.048 & 0.184 \\
        U-Net    & temp   & 0.169 & 0.995 & 0.233 & 0.169 & 0.150 & 1.008 \\
    \end{tabular}
\end{table}

\begin{table}[ht]
    \centering
    \setlength{\tabcolsep}{3pt}
    \caption{ALP-FINEv1.0 test-set metrics. Arrows indicate whether lower ($\downarrow$) or higher ($\uparrow$) is better. $\Delta$\,ACF is the lag-1 autocorrelation difference from OBS. $\Delta\text{Spearman}$ is the intervariable (tas--pr) Spearman correlation difference from OBS, averaged over the 4 seasons.}
    \label{tab:S1.2}
    \begin{tabular}{l rrrr rrrr r}
        & \multicolumn{4}{c}{Precipitation} & \multicolumn{4}{c}{Temperature} & \\
        Model
            & PSS$\uparrow$ & MBE$\downarrow$ & $\Delta$\,ACF$\downarrow$ & RALSD$\downarrow$
            & PSS$\uparrow$ & MBE$\downarrow$ & $\Delta$\,ACF$\downarrow$ & RALSD$\downarrow$
           & $\Delta\text{Spearman}\downarrow$ \\
        EQM + Bilinear                   & 0.963 &  0.290 &  0.033 &  2.620 & 0.898 & -0.464 &  0.036 &  6.961 & 0.033 \\
        CDF-t + Bilinear                 & 0.961 &  0.271 &  0.034 &  2.687 & 0.896 & -0.435 &  0.037 &  6.927 & 0.032 \\
        dOTC + Bilinear                  & 0.964 &  0.045 &  0.034 &  2.115 & 0.898 & -0.481 &  0.036 &  6.902 & 0.011 \\
        EQM + Bilinear + U-Net           & 0.964 &  0.119 &  0.028 &  0.522 & 0.927 & -0.470 &  0.035 &  1.014 & 0.037 \\
        CDF-t + Bilinear + U-Net         & 0.963 &  0.095 &  0.026 &  0.536 & 0.925 & -0.441 &  0.036 &  0.889 & 0.035 \\
        dOTC + Bilinear + U-Net          & 0.935 & -0.383 &  0.015 &  9.318 & 0.925 & -0.497 &  0.033 &  1.069 & 0.010 \\
        EQM + Bilinear + U-Net + CFM     & 0.944 & -0.121 &  0.007 &  2.970 & 0.872 & -0.333 & -0.002 &  5.736 & 0.035 \\
        CDF-t + Bilinear + U-Net + CFM   & 0.945 & -0.156 & -0.004 &  2.978 & 0.868 & -0.306 & -0.012 &  5.785 & 0.032 \\
        dOTC + Bilinear + U-Net + CFM    & 0.889 & -0.963 & -0.036 &  3.367 & 0.878 & -0.357 & -0.057 &  5.445 & 0.091 \\
        EQM + Bilinear + U-Net + DDIM    & 0.944 & -0.083 &  0.005 &  8.466 & 0.872 & -0.309 & -0.002 &  5.906 & 0.029 \\
        CDF-t + Bilinear + U-Net + DDIM  & 0.946 & -0.111 & -0.006 &  8.650 & 0.867 & -0.281 & -0.012 &  5.964 & 0.024 \\
        dOTC + Bilinear + U-Net + DDIM   & 0.892 & -0.898 & -0.049 & 10.851 & 0.878 & -0.336 & -0.057 &  5.627 & 0.081 \\
        fine-scale EQM                   & 0.970 &  0.205 &  0.031 &  0.715 & 0.929 & -0.462 &  0.035 &  0.723 & 0.045 \\
    \end{tabular}
\end{table}

\clearpage
\noappendix      
\bibliographystyle{copernicus}
\bibliography{Bibliography.bib}
\end{document}